\pdfoutput=1
\documentclass[11pt,a4paper]{article}
\usepackage[T1]{fontenc}
\usepackage[utf8]{inputenc}
\usepackage{lmodern}
\usepackage{textcomp}
\usepackage[margin=25mm,top=25mm,bottom=25mm]{geometry}
\usepackage{microtype}
\usepackage{amsmath,amssymb}
\usepackage{graphicx}
\usepackage{booktabs,tabularx,array}
\usepackage[font=small,labelfont=bf,labelsep=period,justification=justified,singlelinecheck=false]{caption}
\usepackage{float,placeins}
\usepackage{pdflscape}
\usepackage[dvipsnames]{xcolor}
\definecolor{wfsblue}{HTML}{1F5FA8}
\usepackage{tikz}
\usetikzlibrary{positioning,arrows.meta}
\usepackage{enumitem}
\setlist{itemsep=2pt,topsep=4pt,leftmargin=1.6em}
\usepackage{titlesec}
\titleformat{\section}{\large\bfseries}{\thesection}{0.6em}{}
\titleformat{\subsection}{\normalsize\bfseries}{\thesubsection}{0.6em}{}
\titleformat{\subsubsection}{\normalsize\itshape}{\thesubsubsection}{0.6em}{}
\titlespacing*{\section}{0pt}{14pt}{6pt}
\titlespacing*{\subsection}{0pt}{10pt}{4pt}
\titlespacing*{\subsubsection}{0pt}{8pt}{3pt}
\usepackage{fancyhdr}
\fancypagestyle{plain}{\fancyhf{}\fancyfoot[C]{\small\thepage}}
\usepackage{url}
\usepackage[colorlinks=true,linkcolor=wfsblue,citecolor=wfsblue,urlcolor=wfsblue,pdftitle={First Operational Verification of the WeatherEx Forecasting System (WFS), 2018-2026},pdfauthor={Akshay Sunil, Rashad P. E.}]{hyperref}
\usepackage[nameinlink,capitalise]{cleveref}

\newenvironment{refs}{\small\begin{list}{}{\setlength{\leftmargin}{1.6em}\setlength{\itemindent}{-1.6em}\setlength{\itemsep}{2pt}\setlength{\parsep}{0pt}}}{\end{list}}
\renewenvironment{abstract}{\small\begin{center}\bfseries Abstract\end{center}\vspace{-4pt}\begin{quote}\noindent\ignorespaces}{\end{quote}}
\let\oldsection\section
\renewcommand{\section}{\FloatBarrier\oldsection}

\title{\vspace{-10mm}\bfseries First Operational Verification of a Kilometre-Scale Regional Forecasting System for India: The WeatherEx Forecasting System (WFS), 2018--2026}
\author{Akshay Sunil and Rashad P.\,E.\\[2pt]
\small WeatherEx.ai, Experiqs Pvt.\ Ltd., RBTIC Building, IIT Bombay, Mumbai 400076, India\\
\small \href{mailto:info@experiqs.tech}{info@experiqs.tech}}
\date{\small 1 December 2026}

\begin{document}
\maketitle
\thispagestyle{plain}
\begin{abstract}
We present, to our knowledge, the first multi-case operational verification of a kilometre-scale regional forecasting system for India against dense state and municipal observation networks. The WeatherEx Forecasting System (WFS) couples an in-house data assimilation system with a regionally customised physics suite and issues 3–9~km forecasts four times daily with 15-min output. The core of the evaluation is the set of \textbf{real-time operational forecasts issued during the 2026 monsoon} for major Indian locations: Mumbai (5–10 July), the Palghar–Mumbai Metropolitan Region (22–23 July) and Kerala (17–18 June, 22 June, 8 July, 20–21 July and 31 July – 2 August). These are complemented by two retrospective extremes (Kerala, August 2018; Himachal Pradesh, July 2023), eight irradiance periods at the Pavagada and Noorsar solar parks and one plant-level power record. For the Kerala extreme of 31 July – 2 August 2026, the operational 6~km product gave RMSE 72.7~mm at 108 KSDMA stations, POD 0.83 at 100~mm with no false alarms and CSI 0.44 at 150~mm. Against the KSDMA analysis, WFS outperformed the ECMWF global forecast at the warning thresholds: CSI 0.59 versus 0.48 at $\geq$64.5~mm and 0.38 versus 0.05 at $\geq$115.6~mm, with fractions skill score at ~25~km of 0.69 versus 0.14 for very heavy rainfall and an area-mean category bias of $-$0.03 versus $-$0.56. For the Kerala floods of 7–10 August 2018, WFS achieved $r$ = 0.72, NSE = 0.52 and bias +8\% against gauges, versus $r$ = 0.38, NSE = $-$0.08 and $-$34\% for GFS 0.25$^\circ$. Over Mumbai the forecast 24-h maximum on 5 July 2026 ($\approx$303~mm) was within 3\% of the highest MCGM gauge (310.6~mm), and the Palghar extreme of 22–23 July was located one day ahead. Day-ahead irradiance MAE was 23–24 W\,m$^{-2}$ ($R^2$ $\geq$ 0.97) in the dry season. The results show that customised physics and regional initial conditions, not resolution alone, deliver the gain over global guidance. The residual errors are a regime-dependent amount bias of about one IMD category and core displacement of 30–80~km.

\end{abstract}

\section{Introduction}\label{sec:1}

Most monsoon losses in India are caused by rainfall organised below the scales resolved by global prediction systems: orographic bands on the Western Ghats, coastal convergence over the Konkan and Kerala coasts, Himalayan extremes and urban convection over Mumbai. Global systems (GFS, IFS, ICON; 9–25~km) smooth terrain and coastlines and spread the heaviest rainfall; IMD's Bharat Forecast System has recently reduced the operational global grid spacing over India to about 6~km (MoES, 2025). Disaster management authorities, municipal storm-water services and solar generators, however, need amounts at the right place one or more days ahead at the scale of a district, ward or plant, and the value of kilometre-scale forecasts must be demonstrated against dense local observations rather than coarse gridded analyses.

Published verification of kilometre-scale forecasts over India is largely retrospective and research-mode. To our knowledge, no previous study has verified a regional system running operationally in real time across multiple Indian regimes against state (KSDMA) and municipal (MCGM) gauge networks and against plant-level solar measurements. This paper provides that verification for WFS. Its contributions are:

\begin{itemize}
\item an operational, real-time verification of rainfall forecasts over Mumbai, the Palghar coast and Kerala (June–August 2026) against approximately 119 MCGM and 108 KSDMA gauges, with direct comparison to IMD-GFS, NCMRWF-Midhuna and ECMWF;
\item retrospective benchmarks for two historic extremes (Kerala 2018, Himachal Pradesh 2023) against global forecasts, reanalyses and satellite estimates;
\item irradiance and power verification at Pavagada (Karnataka), Noorsar (Rajasthan) and a rooftop plant;
\item a quantified error budget (amount bias, displacement, representativeness) that defines the calibration targets for the 2026–27 operational cycle.
\end{itemize}

Section~\ref{sec:2} describes the system and data, Section~\ref{sec:3} the methods, Section~\ref{sec:4} the results, and Sections 5–6 the discussion and conclusions.

\section{Forecasting system and data}\label{sec:2}

\subsection{The WeatherEx Forecasting System}\label{sec:2.1}

WFS is an operational numerical forecasting system developed and run by WeatherEx.ai (Experiqs Pvt. Ltd.). It produces forecasts over India at grid spacings of 9, 6, 4 and 3~km, four times daily, with 15-min output delivered through an application programming interface (API) and archived for verification. All 2026 cases in this paper are real-time operational forecasts verified exactly as issued, without re-running; the 2018 and 2023 cases are retrospective forecasts made with the same system.

Three elements distinguish WFS from a generic high-resolution configuration.

\begin{itemize}
\item \textbf{Initial-condition assimilation.} An in-house, cycled assimilation system builds the initial state over India from conventional, satellite and private surface observations. The regional analysis controls the position and timing of monsoon troughs, offshore vortices and moisture plumes, and hence where the first heavy rainfall develops.
\item \textbf{Customised physics.} Rainfall regimes differ between the Himalaya, the Indo-Gangetic Plain, the arid north-west, the Western and Eastern Ghats, the coastal belts and the north-east. WFS therefore uses a physics suite customised for Indian regimes: the representation of convection, cloud microphysics, the boundary layer and the land and urban surface is selected and tuned for each region by observation-based scoring of candidate configurations (illustrated for Kerala in Section~\ref{sec:4.1}.2). This targets the processes that control orographic enhancement on the Ghats, coastal convergence and urban convection.
\item \textbf{Data-driven post-processing.} AI/ML post-processing corrects residual systematic errors and refines local guidance.
\end{itemize}

The specific schemes and parameter settings are proprietary and are not described; this paper evaluates the end-to-end operational product.

\begin{table}[!htbp]
\centering\small
\caption{Functional components of WFS.}\label{tab:1}
\begin{tabularx}{\textwidth}{@{}>{\raggedright\arraybackslash}X>{\raggedright\arraybackslash}X>{\raggedright\arraybackslash}X@{}}
\toprule
Component & Function & Relevance to verification \\
\midrule
Regional numerical core & High-resolution simulation of circulation, moisture transport, terrain forcing and precipitation & Provides physically consistent regional fields \\
Initial-condition assimilation & Cycled in-house analysis from conventional, satellite and private surface observations & Controls the position and timing of rain-producing systems \\
Customised physics & Convection, microphysics, boundary-layer and land/urban-surface representation selected and tuned for each regime & Controls rainfall intensity, orographic enhancement and urban convection \\
AI/ML post-processing & Data-driven correction and refinement of the operational guidance & Bias correction and local refinement \\
Verification & Comparison with station observations and gridded analyses & Quantifies continuous error, event detection and limitations \\
\bottomrule
\end{tabularx}
\end{table}

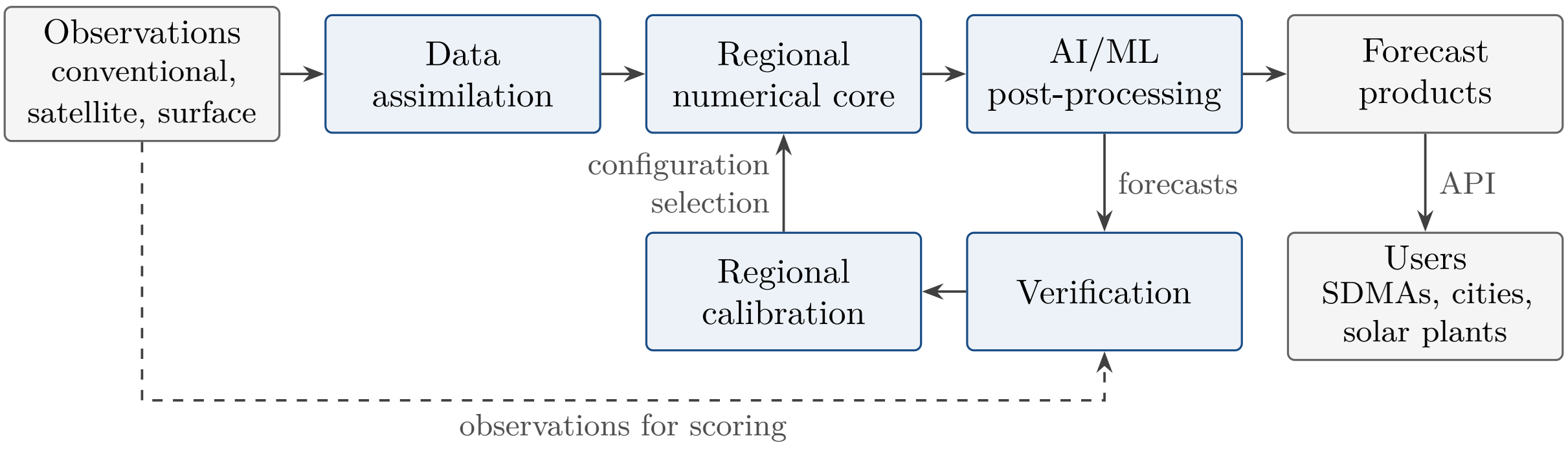
\begin{figure}[!htbp]
\centering
\begin{tikzpicture}[
  font=\small, node distance=10mm and 4.5mm,
  box/.style={draw=wfsblue!80!black, fill=wfsblue!8, rounded corners=2pt, minimum height=12mm, text width=25.5mm, align=center, line width=0.6pt},
  obs/.style={draw=black!60, fill=black!4, rounded corners=2pt, minimum height=12mm, text width=25.5mm, align=center, line width=0.6pt},
  arr/.style={-{Stealth[length=2.2mm]}, line width=0.7pt, black!75},
  lab/.style={font=\footnotesize, text=black!70}]
\node[obs] (obs) {Observations\\[-1pt]{\footnotesize conventional, satellite, surface}};
\node[box, right=of obs] (da) {Data\\assimilation};
\node[box, right=of da] (core) {Regional\\numerical core};
\node[box, right=of core] (pp) {AI/ML\\post-processing};
\node[obs, right=of pp] (prod) {Forecast\\products};
\node[box, below=of core] (cal) {Regional\\calibration};
\node[box, below=of pp] (ver) {Verification};
\node[obs, below=of prod] (users) {Users\\[-1pt]{\footnotesize SDMAs, cities,\\[-1pt] solar plants}};
\draw[arr] (obs) -- (da);
\draw[arr] (da) -- (core);
\draw[arr] (core) -- (pp);
\draw[arr] (pp) -- (prod);
\draw[arr] (prod) -- node[right, lab]{API} (users);
\draw[arr] (pp) -- node[right, lab]{forecasts} (ver);
\draw[arr] (ver) -- (cal);
\draw[arr] (cal) -- node[left, lab, align=right]{configuration\\selection} (core);
\draw[arr, dashed] (obs.south) |- ([yshift=-5mm]ver.south) node[pos=0.75, below, lab]{observations for scoring} -- (ver.south);
\end{tikzpicture}

\caption{The WFS forecasting and verification cycle. Verification against observations informs the regional calibration that selects each operational configuration.}\label{fig:o1}
\end{figure}

\subsection{Observations and reference datasets}\label{sec:2.2}

\begin{table}[!htbp]
\centering\small
\caption{Observational and reference datasets.}\label{tab:2}
\begin{tabularx}{\textwidth}{@{}>{\raggedright\arraybackslash}X>{\raggedright\arraybackslash}Xll@{}}
\toprule
Dataset & Type & Resolution & Section \\
\midrule
MCGM automatic rain gauges & Station, 24~h totals & $\sim$119 sites, Mumbai & 4.3, 4.4 \\
KSDMA rain gauges and analyses & Station and interpolated & 108 stations; district & 4.5, 4.6 \\
IMD gridded rainfall (Pai et al., 2014) & Gauge analysis & 0.25$^\circ$ & 4.2 \\
CHIRPS v2.0 (Funk et al., 2015) & Satellite–gauge blend & 0.05$^\circ$ & 4.1 \\
GPM IMERG (Huffman et al., 2019) & Satellite & 0.1$^\circ$ & 4.1, 4.2 \\
ERA5 and ERA5-Land (Hersbach et al., 2020) & Reanalysis & 0.25$^\circ$ and 0.1$^\circ$ & 4.1 \\
GFS, IMD-GFS, NCMRWF-Midhuna, ECMWF & Forecast baselines & 6–25~km & 4.1, 4.2, 4.5, 4.6 \\
Plant pyranometers and meters, Pavagada, Noorsar, Kharda & Plane-of-array irradiance; AC power & Site & 4.7 \\
\bottomrule
\end{tabularx}
\end{table}

\subsection{Case overview}\label{sec:2.3}

\begin{table}[!htbp]
\centering\footnotesize
\caption{Cases evaluated.}\label{tab:3}
\begin{tabularx}{\textwidth}{@{}l>{\raggedright\arraybackslash}X>{\raggedright\arraybackslash}X>{\raggedright\arraybackslash}X>{\raggedright\arraybackslash}Xl@{}}
\toprule
Section & Case & Mode & Period & Principal reference & Figures \\
\midrule
4.1 & Kerala floods & Retrospective benchmark & 7–10 and 14–18 Aug 2018 & Gauges, IMD, CHIRPS, IMERG & \ref{fig:o2}--\ref{fig:o5} \\
4.2 & Himachal Pradesh (Western Himalaya) extreme rainfall & Retrospective benchmark & 9–11 Jul 2023 & IMD gridded & \ref{fig:o6} \\
4.3 & Mumbai monsoon spell & Real-time operational & 5–10 Jul 2026 & MCGM gauges & \ref{fig:o7}--\ref{fig:o11} \\
4.4 & Palghar–Mumbai Metropolitan Region extreme rainfall & Real-time operational, day 1 & 22–23 Jul 2026 & MCGM, IMD, field reports & \ref{fig:o12} \\
4.5 & Kerala: 17–18 Jun, 22 Jun, 8 Jul, 20–21 Jul & Real-time operational & 16 Jun–21 Jul 2026 & KSDMA; IMD-GFS, NCMRWF-Midhuna & \ref{fig:o13}--\ref{fig:o16} \\
4.6 & Kerala extreme rainfall (Kannur, Wayanad, Kozhikode) & Real-time operational, 6~km and 4~km & 31 Jul–2 Aug 2026 & 108 KSDMA gauges; ECMWF & \ref{fig:o17}--\ref{fig:o19} \\
4.7 & Solar irradiance and plant power & Intraday and day-ahead & Aug 2024–Jun 2025 & Plant measurements & \ref{fig:o20}--\ref{fig:o28} \\
\bottomrule
\end{tabularx}
\end{table}

\section{Verification methodology}\label{sec:3}

\subsection{Continuous scores}\label{sec:3.1}

Rainfall is verified as 24-hour accumulations on the IMD rainfall day (0830–0830 IST; 03–03 UTC) unless otherwise stated. For forecasts $F_i$ and observations $O_i$ at N stations or grid cells, the standard continuous scores are (Wilks, 2011):

\begin{equation}
\mathrm{Bias} = \frac{1}{N}\sum_{i}(F_i - O_i), \qquad \mathrm{MAE} = \frac{1}{N}\sum_i |F_i - O_i|, \qquad \mathrm{RMSE} = \sqrt{\frac{1}{N}\sum_i (F_i - O_i)^2}
\end{equation}

\begin{equation}
\mathrm{NSE} = 1 - \frac{\sum_i (F_i - O_i)^2}{\sum_i (O_i - \bar{O})^2}
\end{equation}

The Nash–Sutcliffe efficiency (Nash and Sutcliffe, 1970) equals 1 for a perfect forecast and 0 for a forecast no better than the observed mean. Spatial correlation $r$ is the Pearson correlation across grid cells. The mean squared error may be decomposed into bias, amplitude and pattern components (Murphy, 1988):

\begin{equation}
\mathrm{MSE} = (\bar{F} - \bar{O})^2 + (\sigma_F - r\,\sigma_O)^2 + (1 - r^2)\,\sigma_O^2
\end{equation}

It follows that NSE cannot exceed $r^2$ when both are computed on the same sample.

\subsection{Categorical scores}\label{sec:3.2}

For a given threshold, forecast–observation pairs are classified as hits $a$, false alarms $b$, misses $c$ and correct negatives $d$:

\begin{equation}
\mathrm{POD} = \frac{a}{a+c}, \quad \mathrm{FAR} = \frac{b}{a+b}, \quad \mathrm{CSI} = \frac{a}{a+b+c}, \quad \mathrm{FBI} = \frac{a+b}{a+c}, \quad \mathrm{POFD} = \frac{b}{b+d}
\end{equation}

\begin{equation}
\mathrm{ETS} = \frac{a - a_r}{a + b + c - a_r}, \qquad a_r = \frac{(a+b)(a+c)}{a+b+c+d}
\end{equation}

The probability of detection (POD) measures the fraction of observed events that were forecast. The false alarm ratio (FAR) measures the fraction of forecast events that did not occur. The frequency bias index (FBI) indicates whether an event is forecast too often (FBI $>$ 1) or too rarely (FBI $<$ 1). The equitable threat score (ETS) removes hits expected by chance. Where amounts are compared by category, the IMD rainfall categories (Appendix~\ref{app:a}) are used, and agreement is reported as the same category, an adjacent category, or two or more categories apart.

\subsection{Spatial verification and representativeness}\label{sec:3.3}

Point verification penalises a displaced forecast feature twice, as a miss at the observed location and as a false alarm at the forecast location. This ``double penalty'' affects high-resolution forecasts disproportionately. The fractions skill score (FSS; Roberts and Lean, 2008) instead compares the fractions of grid boxes exceeding a threshold within a neighbourhood of size $n$:

\begin{equation}
\mathrm{FSS}_n = 1 - \frac{\sum_i \big(P_{F,i}^{(n)} - P_{O,i}^{(n)}\big)^2}{\sum_i \big(P_{F,i}^{(n)}\big)^2 + \sum_i \big(P_{O,i}^{(n)}\big)^2}
\end{equation}

A rain gauge samples an area of the order of 0.03 m$^{2}$, whereas a 9~km grid cell represents 81~km$^{2}$. In convective rainfall the cell-average amount is expected to fall below most point values within the cell. A cell value exceeding most gauges within it therefore indicates a genuine positive bias; a point maximum exceeding all grid values is expected and does not by itself constitute a miss.

\subsection{Solar irradiance metrics}\label{sec:3.4}

Plane-of-array irradiance is verified at each plant's native logging interval using MAE, RMSE and the coefficient of determination $R^2$, computed over all time steps of each period, including night-time. Including night-time increases $R^2$ and reduces MAE relative to daytime-only scores. For grid applications, the normalised error and the skill relative to a reference forecast are also relevant:

\begin{equation}
\mathrm{nMAE} = \frac{\tfrac{1}{N}\sum_t |F_t - O_t|}{G_{\mathrm{ref}}}, \qquad \mathrm{SS} = 1 - \frac{\mathrm{RMSE}_{\mathrm{WFS}}}{\mathrm{RMSE}_{\mathrm{ref}}}, \qquad k_t = \frac{G_t}{G_{\mathrm{clear},t}}
\end{equation}

Here $G_{\mathrm{ref}}$ is the rated or clear-sky irradiance and the reference is smart persistence of the clear-sky index $k_t$. The mean absolute percentage error is not used: its denominator approaches zero at dawn, dusk and under thick cloud, and it returns values without physical meaning.

\section{Results}\label{sec:4}

\subsection{Kerala floods, August 2018}\label{sec:4.1}

In August 2018 Kerala experienced its heaviest monsoon rainfall in nearly a century (IMD, 2018). The spell of 7–10 August marked the first flood peak and that of 14–18 August the second. The event is a demanding test because rainfall is anchored to the Western Ghats and the coast, while its north–south distribution varies from day to day.

\subsubsection{Comparison with global baselines}\label{sec:4.1.1}

\begin{landscape}
\begin{figure}[p]
\centering
\includegraphics[width=\linewidth]{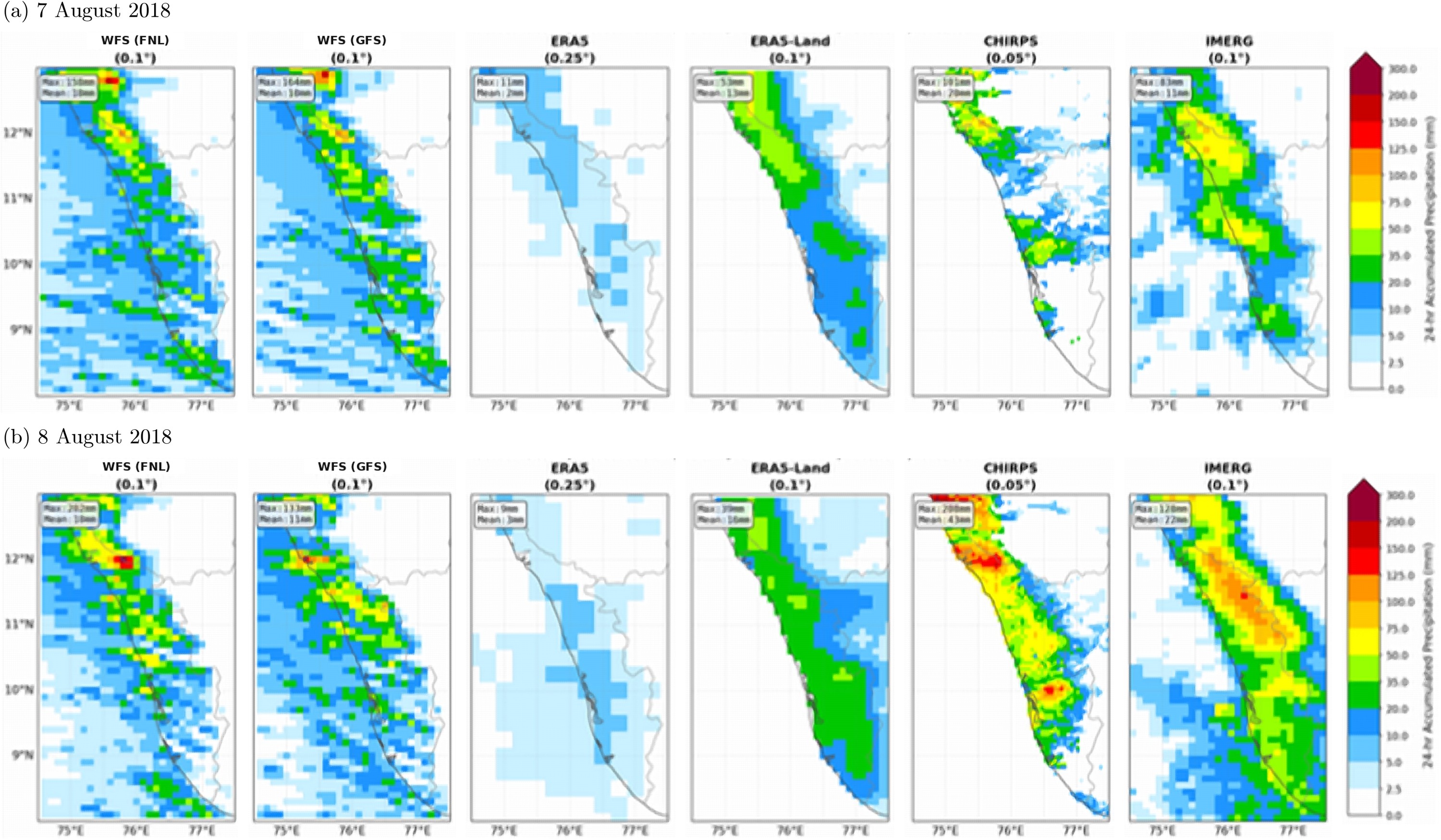}
\caption{24-hour accumulated precipitation over Kerala on (a) 7 August and (b) 8 August 2018. From left: WFS retrospective forecasts initialised from FNL analyses and from GFS (0.1$^\circ$ output), ERA5 (0.25$^\circ$), ERA5-Land (0.1$^\circ$), CHIRPS (0.05$^\circ$) and IMERG (0.1$^\circ$).}\label{fig:o2}
\end{figure}
\end{landscape}

Both WFS forecasts reproduce the band of heavy rainfall along the Ghats and the maximum over northern Kerala (11.5–12.5$^\circ$N), where CHIRPS and IMERG agree on the largest totals (Fig.~\ref{fig:o2}). ERA5 produces almost no rainfall over Kerala on either day, and ERA5-Land distributes light-to-moderate rainfall across the state without an orographic maximum. Over central Kerala on 8 August, WFS amounts remain below CHIRPS.

\begin{table}[!htbp]
\centering\small
\caption{Skill against gauge observations, 7–10 August 2018.}\label{tab:4}
\begin{tabular}{@{}llcccc@{}}
\toprule
System & Grid & r & NSE & Bias & RMSE (mm\,day$^{-1}$) \\
\midrule
WFS & 0.1$^\circ$ output & \textbf{0.72} & \textbf{0.52} & \textbf{+8\%} & \textbf{36.5} \\
ERA5-Land & 0.1$^\circ$ & 0.46 & 0.12 & $-$25\% & 54.3 \\
GFS & 0.25$^\circ$ & 0.38 & $-$0.08 & $-$34\% & 62.1 \\
\bottomrule
\end{tabular}
\end{table}

\begin{figure}[!htbp]
\centering
\includegraphics[width=1.00\textwidth]{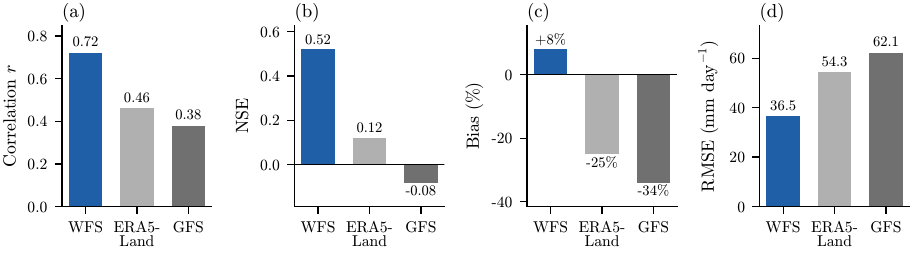}
\caption{Skill of WFS, ERA5-Land and GFS 0.25$^\circ$ against gauge observations over Kerala, 7--10 August 2018: (a) spatial correlation $r$, (b) Nash--Sutcliffe efficiency, (c) relative bias and (d) root-mean-square error. Values as in Table~\ref{tab:4}.}\label{fig:k18skill}
\end{figure}

GFS explains approximately 14\% of the spatial variance ($r^2$ = 0.14) and performs worse than the observed mean (NSE $<$ 0; Fig. \ref{fig:k18skill}). WFS explains approximately 52\% of the variance with a small positive bias. In terms of the decomposition in Section~\ref{sec:3.1}, the improvement arises from all three components: the bias decreases from $-$34\% to +8\%, the amplitude error is reduced as heavy-rainfall cores are produced, and the unexplained pattern variance (1 $-$ $r^2$) falls from 0.86 to 0.48.

\subsubsection{Candidate configurations}\label{sec:4.1.2}

\begin{figure}[!htbp]
\centering
\includegraphics[width=1.00\textwidth]{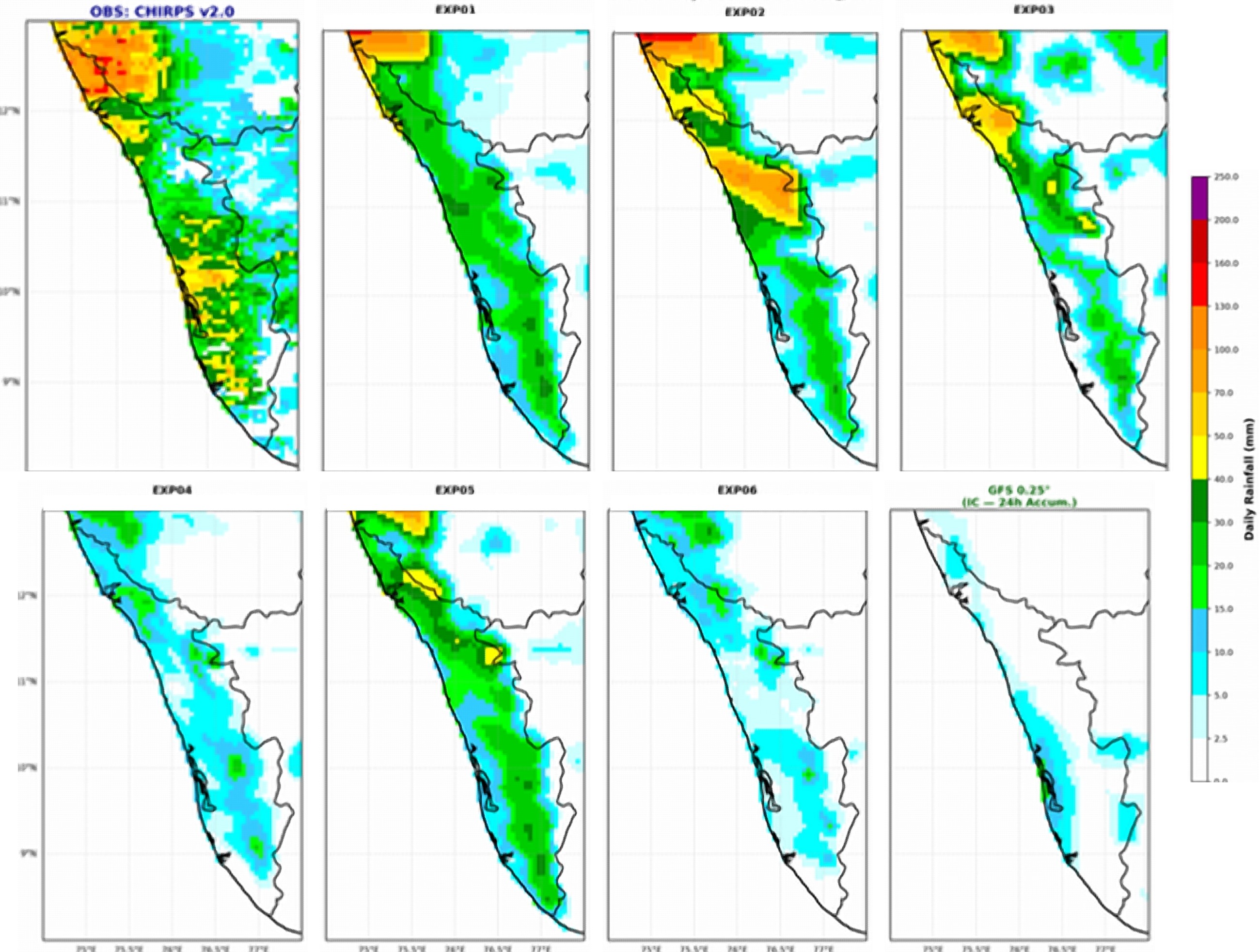}
\caption{Daily rainfall over Kerala, August 2018: CHIRPS v2.0 (upper left), six WFS candidate configurations (EXP01–EXP06) and GFS 0.25$^\circ$ (lower right). Units: mm\,day$^{-1}$.}\label{fig:o3}
\end{figure}

The six candidate configurations differ principally in the location and intensity of the heaviest rainfall (Fig.~\ref{fig:o3}). EXP02 is closest to the observed northern maximum (100–160~mm). EXP01, EXP03 and EXP05 produce moderate totals with differing inland and coastal emphasis, and EXP04 and EXP06 are the driest. All six resolve considerably more structure than GFS 0.25$^\circ$, which produces little rainfall anywhere in the state. Differences of this magnitude between configurations, from identical initial conditions, motivate the selection of the operational configuration by observation-based scoring.

\subsubsection{Spatial error structure, 14–18 August 2018}\label{sec:4.1.3}

\begin{figure}[!htbp]
\centering
\includegraphics[width=1.00\textwidth]{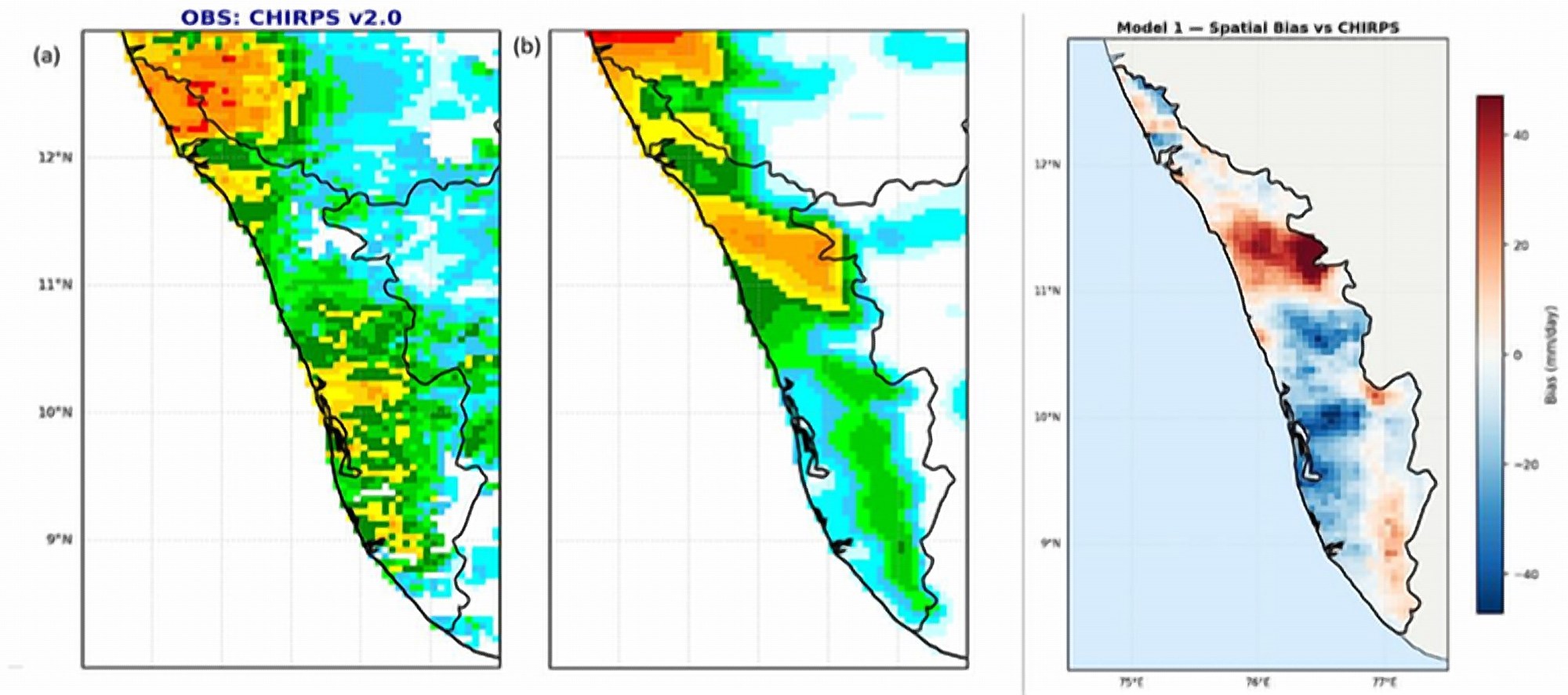}
\caption{Kerala, August 2018: (a) CHIRPS v2.0, (b) WFS, and (c) spatial bias, WFS minus CHIRPS (mm\,day$^{-1}$).}\label{fig:o4}
\end{figure}

\begin{figure}[!htbp]
\centering
\includegraphics[width=0.85\textwidth]{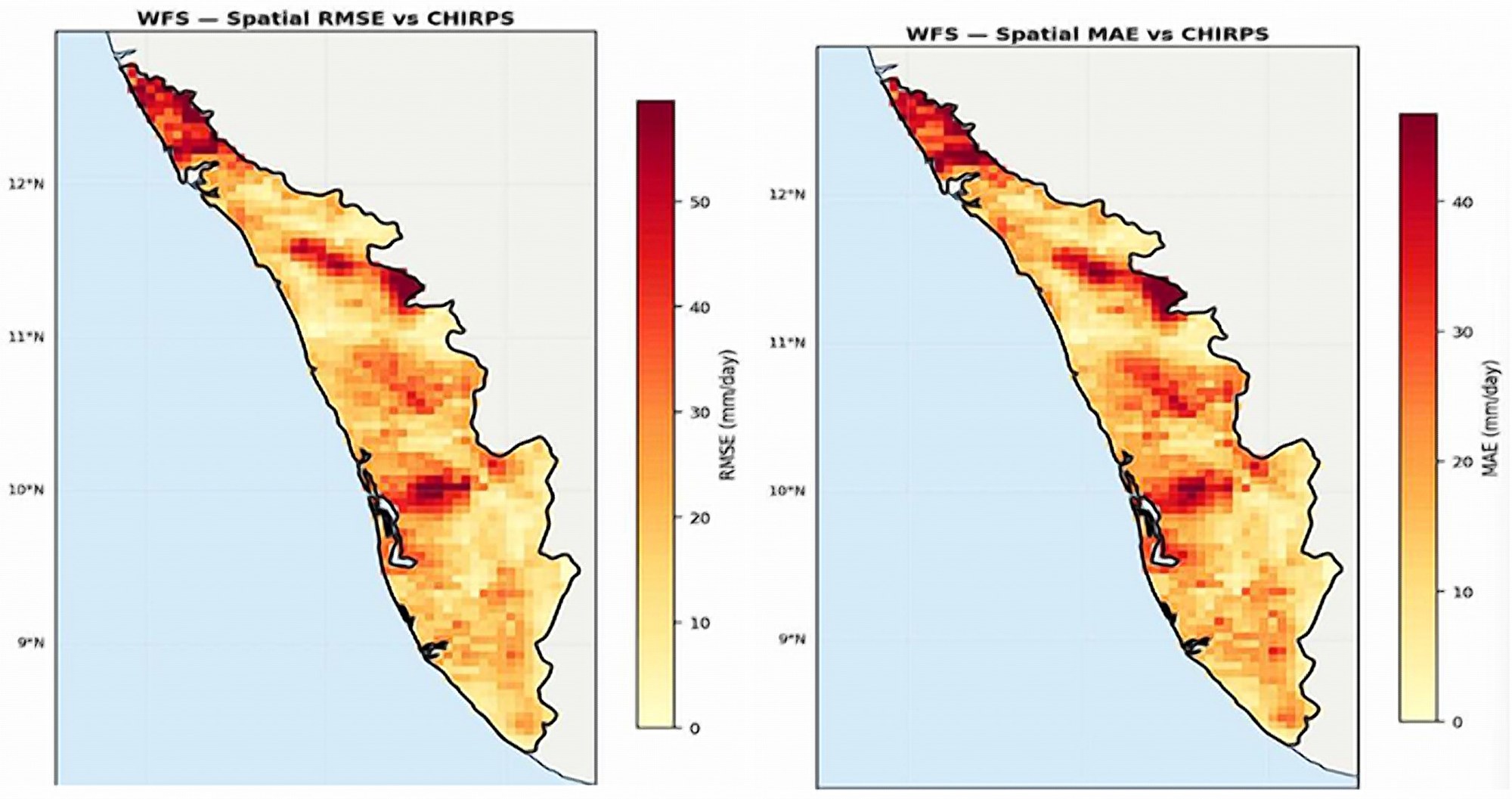}
\caption{Grid-point RMSE (left) and MAE (right) of WFS against CHIRPS, 14–18 August 2018 (mm\,day$^{-1}$).}\label{fig:o5}
\end{figure}

\begin{table}[!htbp]
\centering\small
\caption{Domain scores against IMD observations, 14–18 August 2018.}\label{tab:5}
\begin{tabular}{@{}ll@{}}
\toprule
Score & Value \\
\midrule
RMSE & 21.15~mm\,day$^{-1}$ \\
MAE & 15.73~mm\,day$^{-1}$ \\
Mean bias & $-$6.68~mm\,day$^{-1}$ \\
Spatial correlation r & 0.442 \\
$r^2$ & 0.195 \\
\bottomrule
\end{tabular}
\end{table}

The bias is small over most of the state: much of central and southern Kerala lies within $\pm$20~mm\,day$^{-1}$ of CHIRPS, and the domain-mean bias is $-$6.7~mm\,day$^{-1}$. The error is concentrated on the Ghats, where RMSE reaches 40–55~mm\,day$^{-1}$ over the Kasaragod–Kannur coast, the Kozhikode–Wayanad slopes near 11.2$^\circ$N and the Ernakulam–Idukki hills near 10$^\circ$N. These are the areas of largest observed rainfall, consistent with the usual growth of precipitation error with amount. A bias dipole near 11–11.5$^\circ$N (+40~mm\,day$^{-1}$ on the slopes, $-$20 to $-$40~mm\,day$^{-1}$ to the south) indicates that the orographic maximum is displaced slightly northward and upslope rather than absent. The RMSE/MAE ratio of 1.34 is close to the value of approximately 1.25 expected for Gaussian errors, indicating that the error is not dominated by a small number of outliers. Much of the unexplained variance is attributable to the displacement dipole, which neighbourhood verification (Section~\ref{sec:3.3}) would credit.

\subsection{Western Himalaya, 9–11 July 2023}\label{sec:4.2}

\begin{figure}[!htbp]
\centering
\includegraphics[width=1.00\textwidth]{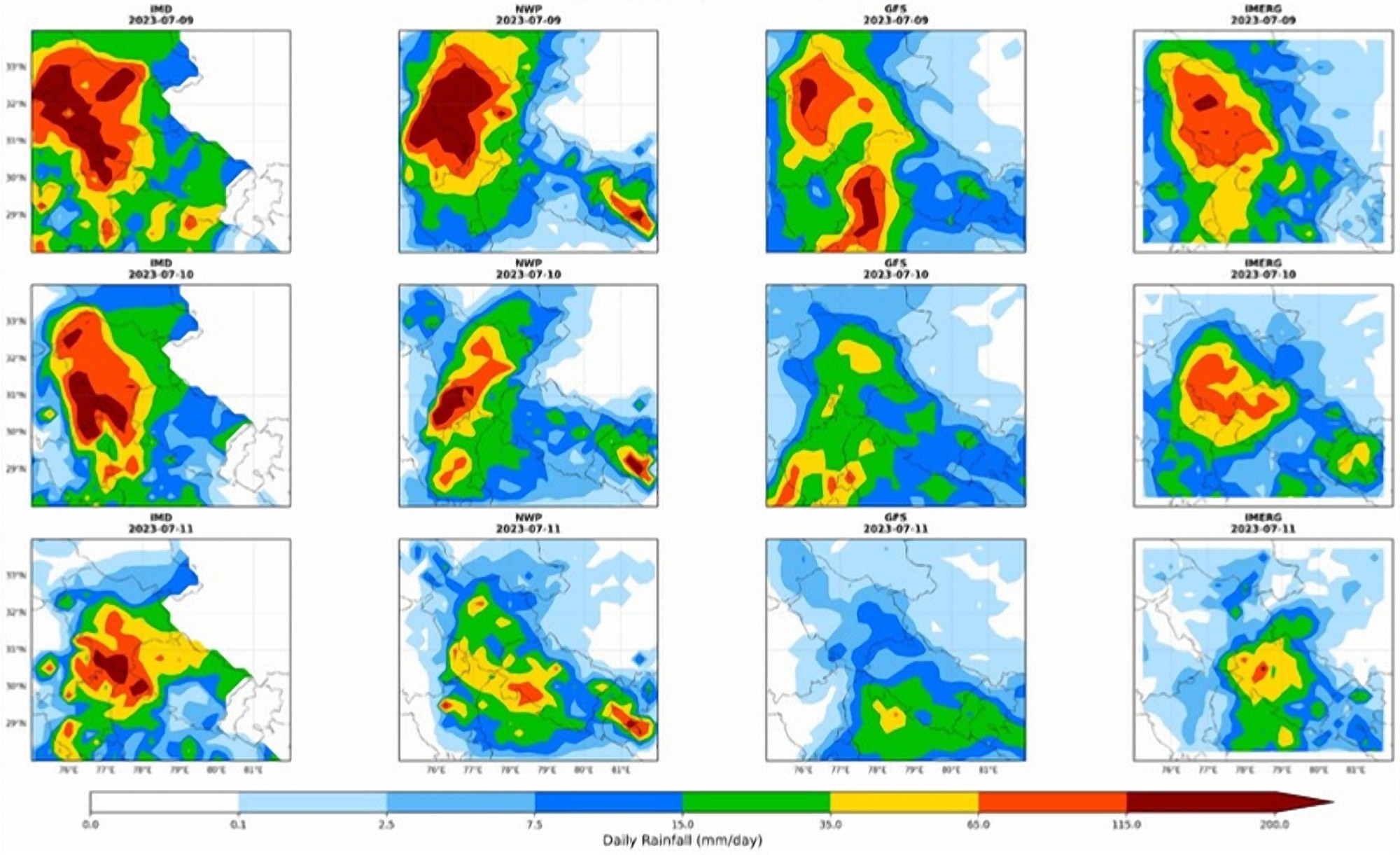}
\caption{Daily rainfall for 9–11 July 2023 (rows) from IMD gridded observations, WFS (labelled ``NWP''), GFS and IMERG (columns). Units: mm\,day$^{-1}$.}\label{fig:o6}
\end{figure}

During 8–11 July 2023, the interaction of a western disturbance with the monsoon circulation produced widespread extremely heavy rainfall over Himachal Pradesh, with floods and landslides along the Beas basin. Figure~\ref{fig:o6} compares WFS with IMD gridded rainfall, GFS and IMERG on a common colour scale.

\begin{table}[!htbp]
\centering\small
\caption{Comparison of the rainfall core by day.}\label{tab:6}
\begin{tabularx}{\textwidth}{@{}l>{\raggedright\arraybackslash}X>{\raggedright\arraybackslash}X>{\raggedright\arraybackslash}X@{}}
\toprule
Day & IMD observed & WFS & GFS \\
\midrule
9 July & Extensive $>$115~mm core, 31–32.5$^\circ$N & Core of comparable extent, position and peak ($>$115~mm) & Core divided in two; northern part too weak \\
10 July & 65–$>$115~mm core over 30.5–32$^\circ$N & Core present but narrower, mostly 35–65~mm & Broad 15–65~mm field without a distinct core \\
11 July & 65–115~mm core near 30.5–31$^\circ$N & Rainfall displaced south-eastward towards Uttarakhand & Little heavy rainfall \\
\bottomrule
\end{tabularx}
\end{table}

WFS gives the most realistic representation on 9 July, the day of greatest impact, and retains a distinct core on 10 July where GFS does not. On 10–11 July the WFS core is too narrow and moves south-eastward prematurely. WFS also maintains a heavy-rainfall cell near 29–30$^\circ$N, 80–81$^\circ$E on all three days that is not present in the IMD analysis; part of this area may lie outside the analysis domain.

\subsection{Mumbai, 5–10 July 2026}\label{sec:4.3}

Early July 2026 was exceptionally wet in Mumbai: the IMD Colaba observatory recorded 791~mm during 1–7 July, exceeding its July normal of 768.5~mm, and Santacruz recorded 879~mm (\href{https://www.newsx.com/india/mumbai-breaks-july-rainfall-average-in-just-7-days-despite-el-nino-heres-why-246212/}{NewsX, 8 July 2026}). The MCGM network of approximately 119 automatic gauges over some 600~km$^{2}$ permits verification at neighbourhood scale.

\subsubsection{Peak day: 5 July 2026}\label{sec:4.3.1}

For the 24 hours ending 08:30 IST on 5 July, public reports of the MCGM network give maxima of 310.6~mm at Vikhroli West, 306.6~mm at Colaba Pumping Station and 301.8~mm at Vikhroli, with several further stations above 200~mm (\href{https://www.businesstoday.in/amp/india/story/mumbai-rains-red-alert-remains-as-300-mm-rain-batters-city-bmc-urges-residents-to-stay-safe-541039-2026-07-05}{Business Today, 5 July 2026}).

\begin{figure}[!htbp]
\centering
\includegraphics[width=1.00\textwidth]{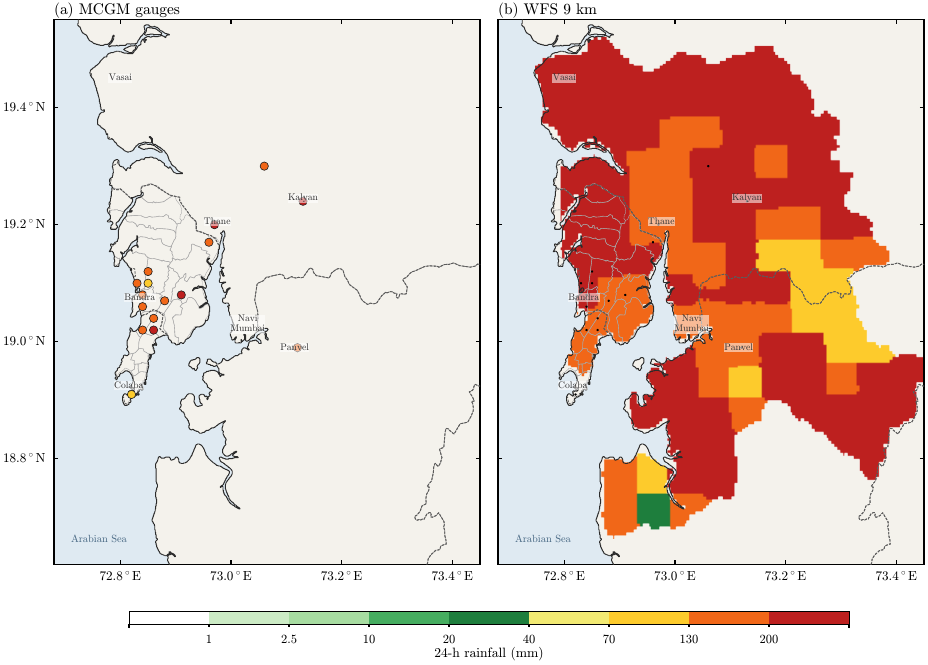}
\caption{Mumbai region, 24-hour rainfall from 03~UTC 4 July to 03~UTC 5 July 2026. (a) Totals at the 16 stations of Table~\ref{tab:7} (approximate station locations); (b) WFS 9~km forecast, with MCGM gauge locations (dots). Redrawn from the operational product graphics: colour categories were digitised onto a regular latitude--longitude grid and are plotted on a common colour scale, so that equal colours denote equal amounts; category boundaries are those of each source product.}\label{fig:o7}
\end{figure}

\begin{figure}[!htbp]
\centering
\includegraphics[width=1.00\textwidth]{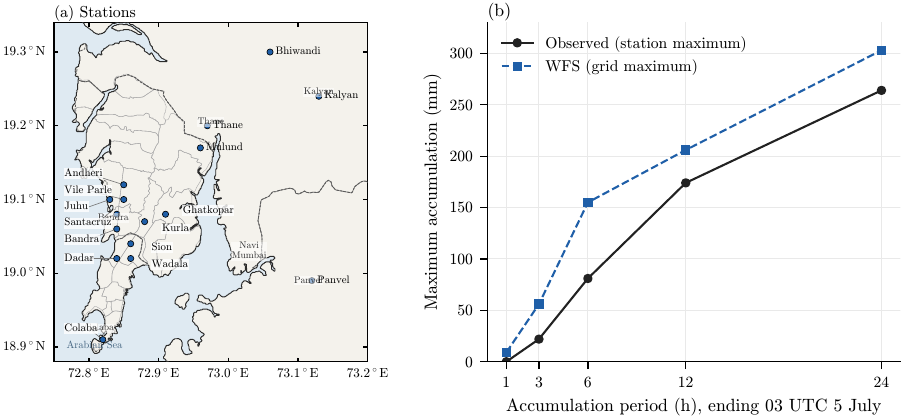}
\caption{Mumbai region, 5 July 2026. (a) Approximate locations of the 16 stations used in Table~\ref{tab:7} and Fig.~\ref{fig:mum5}. (b) Maximum observed station accumulation and maximum WFS grid-point accumulation over 1, 3, 6, 12 and 24~h ending 03~UTC 5 July. Values read from the operational verification graphic ($\pm$5--10~mm).}\label{fig:o8}
\end{figure}

\begin{table}[!htbp]
\centering\small
\caption{24-hour totals at the 16 stations of Fig.~\ref{fig:o8} (values read from the figure, $\pm$5–10~mm).}\label{tab:7}
\begin{tabularx}{\textwidth}{@{}>{\raggedright\arraybackslash}Xlll@{}}
\toprule
Quantity & Observed & WFS & Difference \\
\midrule
Station mean & $\sim$174~mm & $\sim$210~mm & +36~mm (+21\%) \\
Range of station differences & $\sim$125–275~mm & $\sim$155–318~mm & +30 to +45~mm \\
Domain maximum, 24~h & 310.6~mm (MCGM report) & $\sim$303~mm & approximately $-$8~mm \\
Maximum, 6~h & $\sim$80~mm & $\sim$155~mm & approximately +75~mm \\
\bottomrule
\end{tabularx}
\end{table}

\begin{figure}[!htbp]
\centering
\includegraphics[width=1.00\textwidth]{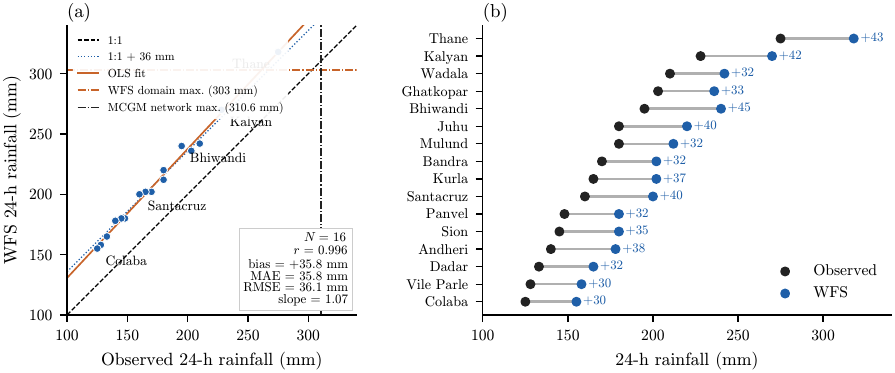}
\caption{Observed and WFS 24-hour rainfall at 16 stations of the Mumbai region, 24 hours ending 03~UTC 5 July 2026, values read from the operational verification graphic ($\pm$5--10~mm). (a) WFS against observed totals, with the 1:1 line, the 1:1 line offset by the mean difference, the WFS domain maximum and the highest MCGM gauge. (b) Station totals ordered by observed amount; labels give WFS minus observed (mm).}\label{fig:mum5}
\end{figure}

The WFS domain maximum ($\sim$303~mm) lies within approximately 3\% of the highest gauge in the network (310.6~mm). Since a 9~km cell average is expected to fall below the highest point value within it (Section~\ref{sec:3.3}), this indicates accurate prediction of the extreme. All 16 stations are over-forecast by a similar margin, and the ranking of stations is reproduced (Fig. \ref{fig:mum5}) (Thane, Kalyan and Wadala wettest; Colaba and Vile Parle driest). This pattern denotes an amplitude bias rather than a placement error, and is amenable to statistical correction (Section~\ref{sec:5.2}). At 6~h the forecast maximum is approximately twice the observed, whereas the two converge at 12–24~h, indicating that the heaviest rainfall was forecast to arrive a few hours early. The stations in Fig.~\ref{fig:o8} include IMD observatories and stations outside MCGM limits (Thane, Kalyan, Bhiwandi and Panvel). The gauge layer in Fig.~\ref{fig:o7} is subject to further quality control; the quantitative results above rest on Fig.~\ref{fig:o8}.

\subsubsection{The spell: 6–10 July 2026}\label{sec:4.3.2}

\begin{figure}[!htbp]
\centering
\includegraphics[width=1.00\textwidth]{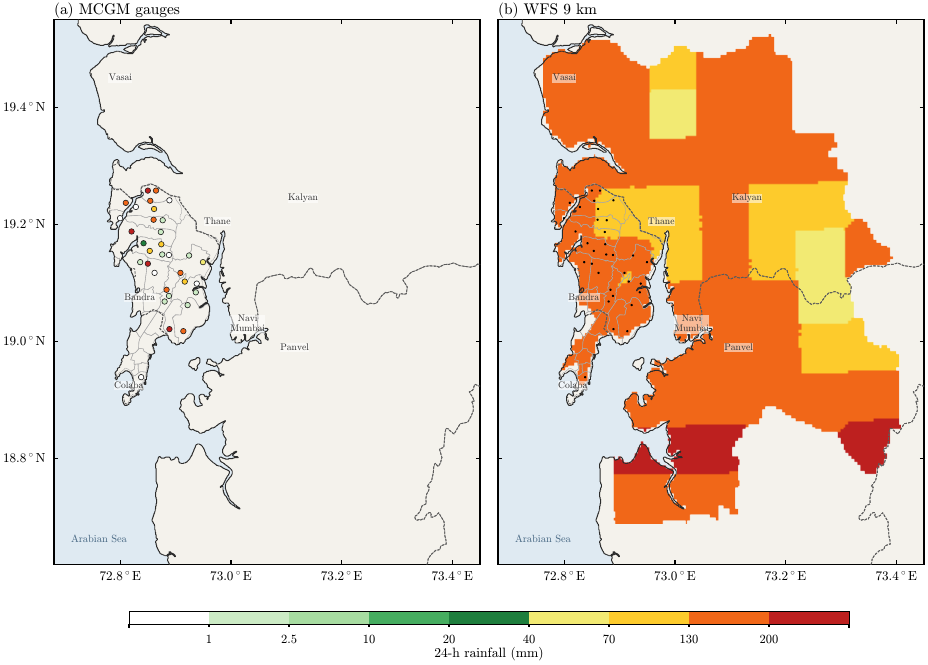}
\caption{Mumbai region, 24-hour rainfall from 03~UTC 6 July to 03~UTC 7 July 2026: (a) MCGM gauges and (b) WFS 9~km forecast, with gauge locations (dots). Redrawn from the operational product graphics: colour categories were digitised onto a regular latitude--longitude grid and are plotted on a common colour scale, so that equal colours denote equal amounts; category boundaries are those of each source product. Gauge symbols were detected automatically and overlapping gauges may be missing.}\label{fig:o9}
\end{figure}

\begin{figure}[!htbp]
\centering
\includegraphics[width=1.00\textwidth]{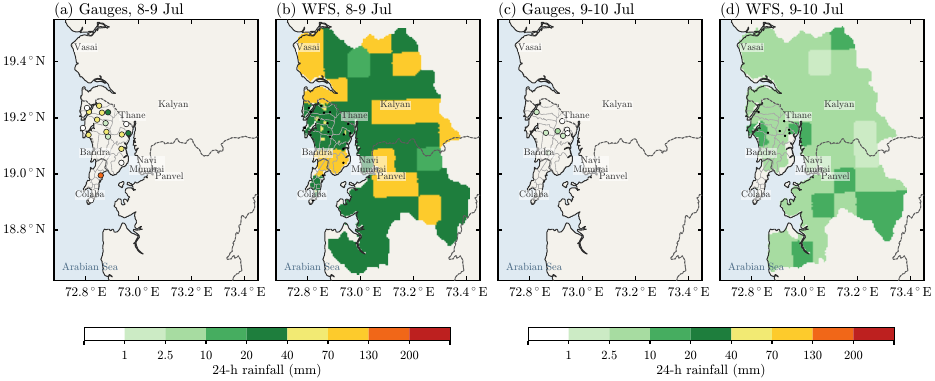}
\caption{As Fig.~\ref{fig:o9}, for 03~UTC 8 July to 03~UTC 9 July (a, gauges; b, WFS) and 03~UTC 9 July to 03~UTC 10 July 2026 (c, gauges; d, WFS).}\label{fig:o10}
\end{figure}

\begin{table}[!htbp]
\centering\small
\caption{Agreement between MCGM gauges and WFS by IMD rainfall category.}\label{tab:8}
\begin{tabularx}{\textwidth}{@{}l>{\raggedright\arraybackslash}X>{\raggedright\arraybackslash}X>{\raggedright\arraybackslash}X@{}}
\toprule
24~h ending 03 UTC & Majority of gauges & WFS over the gauge area & Agreement \\
\midrule
7 July & 70–130, 130–200 and $>$200~mm & 130–200~mm; 70–130~mm over western suburbs & Same or adjacent category \\
9 July & 40–70 and 70–130~mm & 40–70 and 70–130~mm & Same category \\
10 July & 1–10~mm & 2.5–10~mm; 10–20~mm over western suburbs & Same or adjacent category \\
\bottomrule
\end{tabularx}
\end{table}

On 6–7 July WFS forecast 130–200~mm over most of the city, consistent with a gauge field dominated by very heavy and extremely heavy totals. Forecast amounts decreased by one category from 7 to 9 July and by two categories from 9 to 10 July, in agreement with the observed evolution. Correct prediction of the end of a heavy spell is of comparable operational value to prediction of its onset. A small number of gauges report 1–2.5~mm on each day beside neighbours exceeding 100~mm; these are attributed to incomplete reports. With approximately 9~km cells, four to six grid cells cover the gauge network, so agreement is assessed at city and ward-cluster scale.

\subsubsection{Convective environment, 8–9 July 2026}\label{sec:4.3.3}

\begin{figure}[!htbp]
\centering
\includegraphics[width=1.00\textwidth]{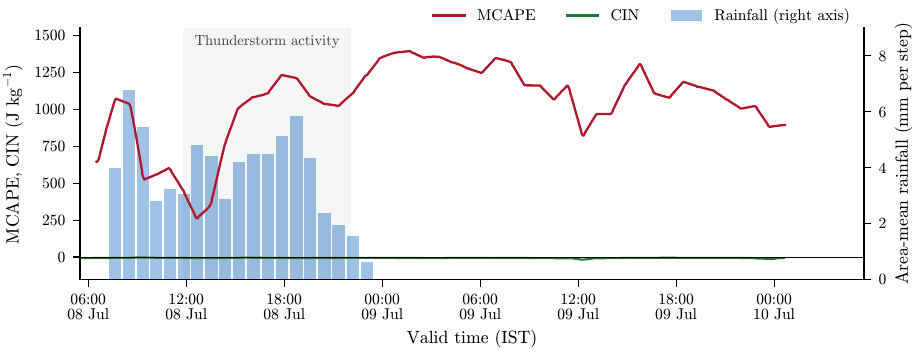}
\caption{WFS forecast of most-unstable convective available potential energy (MCAPE) and convective inhibition (CIN) (left axis), and area-mean rainfall per output step (bars, right axis), Mumbai region, 8--10 July 2026. Shading marks the period of thunderstorm activity. Series redrawn by digitisation of the operational diagnostic graphic.}\label{fig:o11}
\end{figure}

The forecast evolution comprises three phases. At onset (07:00–09:00 IST, 8 July), rainfall begins as MCAPE rises from approximately 650 to 1,100~J\,kg$^{-1}$. During the following four hours MCAPE falls to its minimum of approximately 260~J\,kg$^{-1}$ as instability is consumed by deep convection, while rainfall continues at a reduced rate. MCAPE then recovers to approximately 1,250~J\,kg$^{-1}$ by 17:00 IST, followed by a second rainfall maximum. After rainfall ceases near midnight, MCAPE rises further to approximately 1,400~J\,kg$^{-1}$ and remains above 800~J\,kg$^{-1}$ throughout 9 July, with CIN near zero.

Rainfall therefore ceased while the column remained unstable and uncapped. The end of the event was governed by weakening large-scale ascent and low-level convergence rather than by exhaustion of instability, which is characteristic of the forcing-limited regime of Konkan heavy rainfall. For warning purposes, the end of such events is better anticipated from low-level wind and moisture-flux fields than from CAPE. The forecast sequence is consistent with the observations of Section~\ref{sec:4.3}.2: heavy rainfall on 8–9 July followed by light rainfall on 9–10 July.

\subsection{Palghar–Mumbai extreme rainfall, 22–23 July 2026}\label{sec:4.4}

Heavy rainfall began over Palghar district on the afternoon of 22 July and continued through the night. Dahanu and Talasari talukas were flooded, railway services were suspended and 891 residents were evacuated from Dahanu, Talasari and Palghar talukas (\href{https://www.freepressjournal.in/mumbai/palghar-rains-891-evacuated-schools-shut-ndrf-deployed-as-flood-threat-intensifies}{Free Press Journal, 23 July 2026}).

\begin{figure}[!htbp]
\centering
\includegraphics[width=1.00\textwidth]{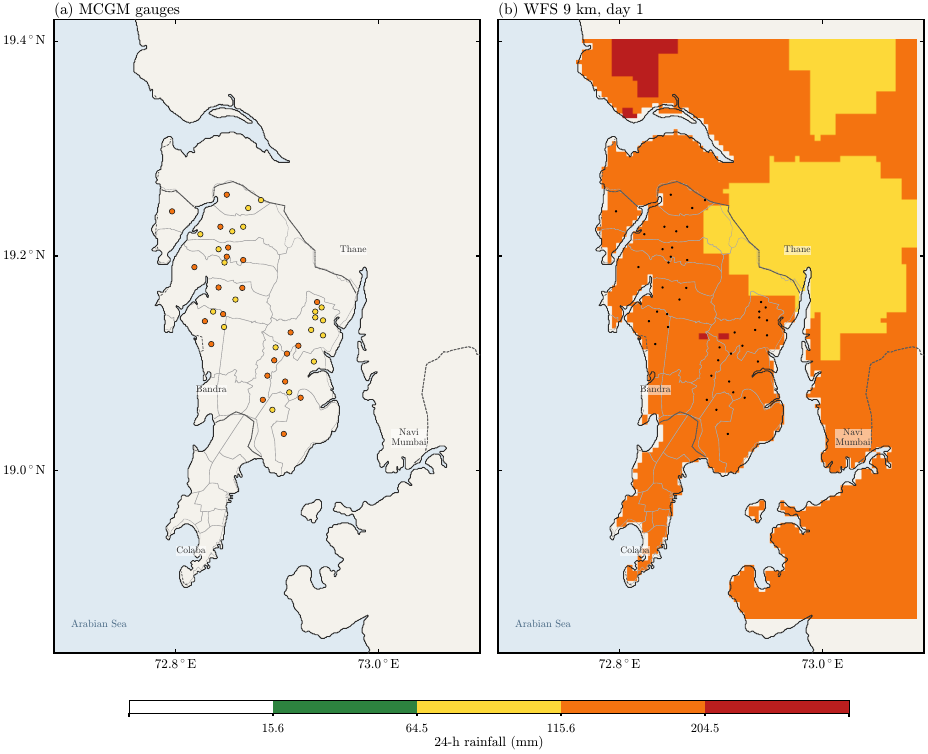}
\caption{Palghar and Mumbai, 22--23 July 2026. (a) MCGM gauges, 24 hours ending 13:30~UTC 23 July (gauges below 15.6~mm not shown); (b) WFS 9~km day-1 forecast, initialised 00~UTC 22 July and valid 00~UTC 22 July to 00~UTC 23 July 2026, with gauge locations (dots). Categories follow the IMD classification. The gauge period extends 13.5 hours beyond the forecast period; Table~\ref{tab:9} therefore uses observations aligned to 03~UTC. Redrawn from the operational product graphics: colour categories were digitised onto a regular latitude--longitude grid and are plotted on a common colour scale, so that equal colours denote equal amounts; category boundaries are those of each source product.}\label{fig:o12}
\end{figure}

\begin{table}[!htbp]
\centering\footnotesize
\caption{WFS forecast amounts and reported observations.}\label{tab:9}
\begin{tabularx}{\textwidth}{@{}l>{\raggedright\arraybackslash}X>{\raggedright\arraybackslash}X>{\raggedright\arraybackslash}Xl>{\raggedright\arraybackslash}X@{}}
\toprule
Location & WFS forecast (mm) & WFS category & Observed, 24~h to 08:30 IST 23 July & Observed category & Agreement \\
\midrule
Talasari & 180–220+ & Very heavy to extremely heavy & 456~mm; flash flooding, NDRF deployed & Extremely heavy & Same or adjacent category \\
Dahanu & $>$204 & Extremely heavy & 419~mm; flash flooding, 694 persons evacuated & Extremely heavy & Same category \\
Boisar & 115.6–204.4 (map category) & Very heavy & 355~mm & Extremely heavy & One category low \\
Palghar & 120–180 & Very heavy & 267~mm; 132 persons evacuated & Extremely heavy & One category low \\
Thane & 70–110 & Heavy & $\sim$99~mm & Heavy & Same category \\
Mumbai (Santacruz) & 120–180 & Very heavy & 63.6~mm & Moderate & One category high \\
Mumbai (Colaba) & 120–180 & Very heavy & 22.2~mm & Moderate & Two categories high \\
\bottomrule
\end{tabularx}
\end{table}

\begin{figure}[!htbp]
\centering
\includegraphics[width=1.00\textwidth]{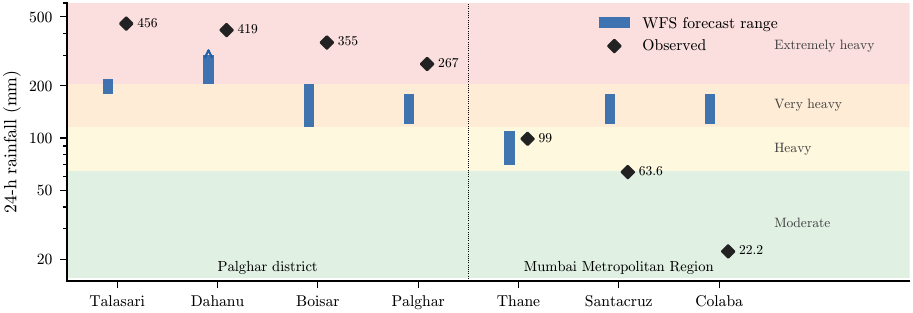}
\caption{WFS day-1 forecast ranges (bars, read from the forecast map) and reported 24-hour totals to 08:30~IST 23 July 2026 (diamonds) at seven locations of the Palghar district and the Mumbai Metropolitan Region. Shading marks the IMD rainfall categories (Appendix~\ref{app:a}); the arrow indicates an open-ended forecast range at Dahanu. Logarithmic ordinate.}\label{fig:pal}
\end{figure}

Sources: Palghar district station totals as compiled from state rain-gauge reports (\href{https://x.com/shetty_athreya/status/2080186699624435980}{Shetty, 23 July 2026}); Mumbai (IMD) and Thane totals from \href{https://www.goodreturns.in/news/mumbai-rains-imd-yellow-alert-in-mumbai-thane-on-july-24-school-holiday-palghar-100-trains-cancelled-1524075.html}{Goodreturns, July 2026}; evacuation figures from the Free Press Journal, as above. A separate report gives 254~mm for Palghar, consistent with the compiled value.

The forecast identified the principal hazard one day in advance (Fig. \ref{fig:pal}). Its only extremely heavy rainfall was placed over Dahanu–Talasari, which recorded the two highest totals in the district (419 and 456~mm), and the north–south decline towards Mumbai was reproduced. In the corridor itself the forecast amounts were lower than observed: the category was correct at Dahanu, but Boisar and Palghar were one category low. Thane was forecast in the correct category. Over Mumbai city the forecast was one to two categories too high for the IMD rainfall day; MCGM gauges read later on 23 July show heavy to very heavy totals, indicating that a substantial part of the city's rainfall fell after the forecast period. The pattern — too little at the extreme and too much on its southern margin — indicates that the rainfall maximum was correctly located but insufficiently concentrated.

\subsection{Kerala, June–July 2026: comparison with IMD-GFS, NCMRWF-Midhuna and KSDMA observations}\label{sec:4.5}

\subsubsection{Resolution of district-scale structure, 17–18 June 2026}\label{sec:4.5.1}

\begin{figure}[!htbp]
\centering
\includegraphics[width=1.00\textwidth]{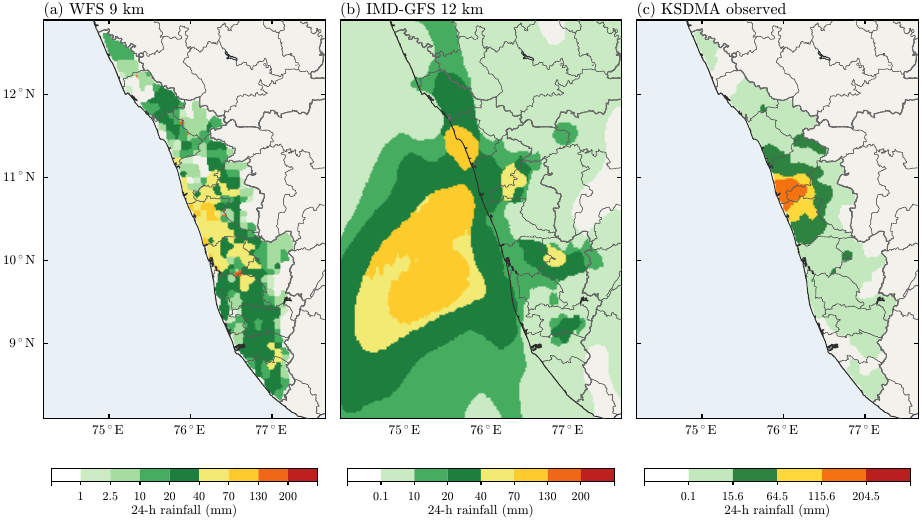}
\caption{24-hour rainfall over Kerala valid 17 June 2026: (a) WFS 9~km (00~UTC 16 June to 00~UTC 17 June); (b) IMD-GFS 12~km forecast from the same initialisation; (c) KSDMA observed rainfall to 08:30~IST 17 June. Redrawn from the operational product graphics: colour categories were digitised onto a regular latitude--longitude grid and are plotted on a common colour scale, so that equal colours denote equal amounts; category boundaries are those of each source product. Panel (b) is georeferenced approximately from the frame of the source graphic.}\label{fig:o13}
\end{figure}

On 17 June observed rainfall peaked at Ponnani, Malappuram (239~mm), with very heavy rainfall over the Thrissur–Malappuram coast and moderate rainfall over most other districts. WFS produced a coherent north–south band with its heaviest cells (70–130~mm) over central Kerala, resembling the observed district pattern but with the core displaced approximately 30–80~km south of the Ponnani maximum. IMD-GFS 12~km placed most of its rainfall offshore with little differentiation over land.

\begin{figure}[!htbp]
\centering
\includegraphics[width=1.00\textwidth]{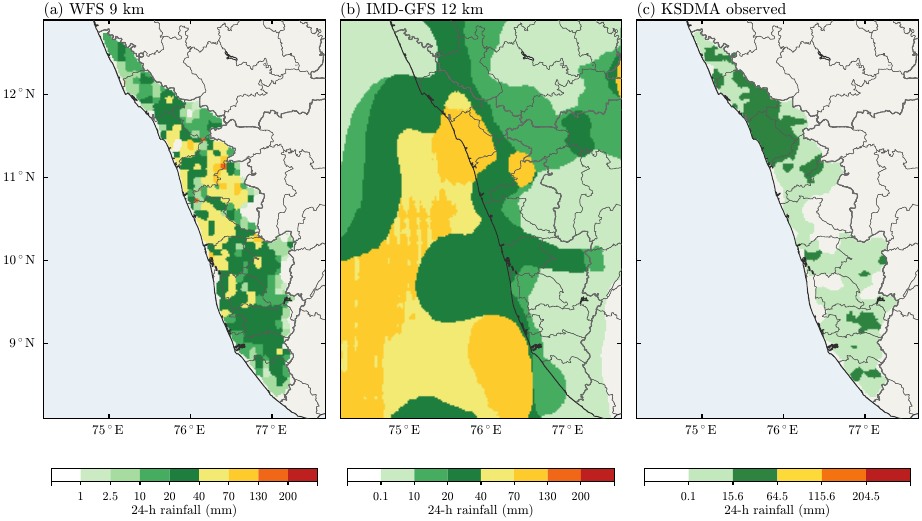}
\caption{As Fig.~\ref{fig:o13}, for 00~UTC 17 June to 00~UTC 18 June 2026: (a) WFS 9~km, (b) IMD-GFS 12~km and (c) KSDMA observations to 08:30~IST 18 June.}\label{fig:o14}
\end{figure}

On 18 June (Fig.~\ref{fig:o14}) the error was of the opposite kind. WFS forecast 40–70~mm over central Kerala, where light rainfall was observed, while the observed maximum (Urumi, Kozhikode, 126~mm) lay in the north. The June cases therefore show a structural advantage over the 12~km global product together with a tendency to over-forecast over central Kerala. A complete comparison should also include IMD's Bharat Forecast System, operational at approximately 6~km since May 2025 (\href{https://www.moes.gov.in/sites/default/files/PIB2147258.pdf}{MoES, 2025}).

\subsubsection{Comparison with KSDMA observations, 22 June and 8 July 2026}\label{sec:4.5.2}

\begin{figure}[!htbp]
\centering
\includegraphics[width=1.00\textwidth]{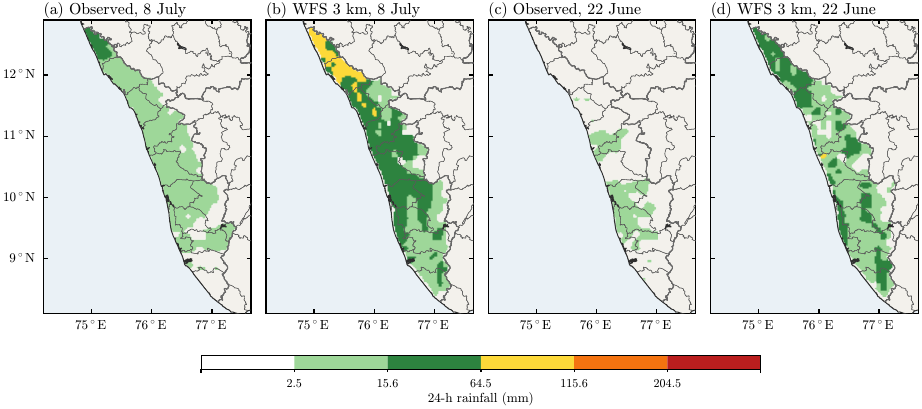}
\caption{KSDMA observed rainfall and WFS 3~km forecasts over Kerala: 24-hour totals for 8 July 2026 (a, observed; b, WFS) and 23-hour totals for 22 June 2026 (c, observed; d, WFS). The observed very light (0.1--2.4~mm) and no-rain categories are merged so that both products share the WFS category boundaries. Redrawn from the operational product graphics: colour categories were digitised onto a regular latitude--longitude grid and are plotted on a common colour scale, so that equal colours denote equal amounts; category boundaries are those of each source product.}\label{fig:o15}
\end{figure}

\begin{table}[!htbp]
\centering\small
\caption{Correspondence of colours between the KSDMA and WFS source graphics underlying Fig.~\ref{fig:o15} (the redrawn figure uses a common colour scale).}\label{tab:10}
\begin{tabular}{@{}lll@{}}
\toprule
Colour & KSDMA observed & WFS forecast \\
\midrule
Pale green & Very light, 0.1–2.4~mm & Light, 2.5–15.6~mm \\
Dark green & Light, 2.5–15.5~mm & Moderate, 15.6–64.5~mm \\
Yellow & Moderate, 15.6–64.4~mm & Heavy, 64.5–115.6~mm \\
\bottomrule
\end{tabular}
\end{table}

On 8 July, light rainfall was observed over most districts, moderate rainfall over Kasaragod and very light rainfall in the far south. WFS forecast moderate rainfall over northern and central Kerala, heavy rainfall over Kasaragod–Kannur and light rainfall in the south. On 22 June, mostly very light rainfall was observed, with light rainfall in central districts and a maximum of 97~mm in Ernakulam district; WFS forecast light rainfall over most of the state with moderate cells along the northern and central coast. On both days the north–south gradient and the location of the wettest district were correctly represented, while amounts were one category too high. This offset on light-to-moderate days is a common characteristic of kilometre-scale forecasts in weakly forced regimes and is addressed in Section~\ref{sec:5.2}.

\subsubsection{Inter-system comparison, 20–21 July 2026}\label{sec:4.5.3}

\begin{figure}[!htbp]
\centering
\includegraphics[width=1.00\textwidth]{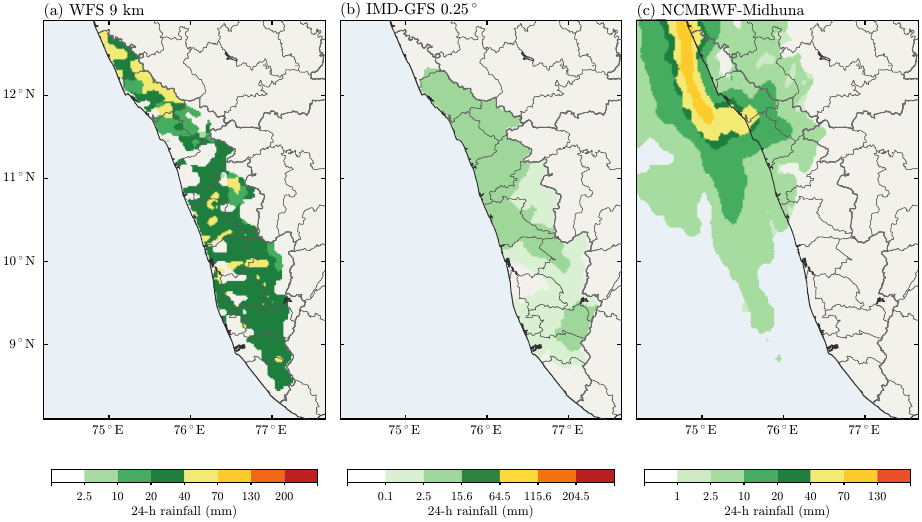}
\caption{24-hour forecasts for 00~UTC 20 July to 00~UTC 21 July 2026: (a) WFS 9~km, (b) IMD-GFS 0.25$^\circ$ (district-level product) and (c) NCMRWF-Midhuna. Redrawn from the operational product graphics: colour categories were digitised onto a regular latitude--longitude grid and are plotted on a common colour scale, so that equal colours denote equal amounts; category boundaries are those of each source product.}\label{fig:o16}
\end{figure}

\begin{table}[!htbp]
\centering\small
\caption{Principal features of the three forecasts.}\label{tab:11}
\begin{tabularx}{\textwidth}{@{}l>{\raggedright\arraybackslash}X>{\raggedright\arraybackslash}X@{}}
\toprule
System & Heaviest rainfall & Pattern \\
\midrule
WFS 9~km & 40–70~mm, northern and central Kerala & Broad inland field, 10–40~mm over most districts \\
IMD-GFS 0.25$^\circ$ & Moderate (15.6–64.4~mm), northern districts & Light rainfall south of Thrissur \\
NCMRWF-Midhuna & 70–200~mm, narrow band at the northern Kerala coast, $\sim$11–12$^\circ$N & Rainfall concentrated on and immediately off the coast \\
\bottomrule
\end{tabularx}
\end{table}

The three systems agree that northern Kerala is wettest but differ in intensity and in whether the maximum lies on the coast or inland, by up to approximately 100~km. In the absence of observations for this day, the comparison characterises inter-system spread rather than relative skill.

\subsection{Kerala extreme rainfall, 31 July – 2 August 2026: station-based verification}\label{sec:4.6}

An extreme monsoon spell affected Kerala during 31 July – 2 August 2026. In the 24 hours ending 08:30 IST on 2 August, very heavy to extremely heavy rainfall occurred over northern Kerala, with 439~mm at Cherupuzha (Kannur), 380~mm at Tatamala Estate (Wayanad) and 356.5~mm at Ayyankunnu (Kannur). Two archived WFS products were verified: the 6~km operational product and a 4~km high-resolution diagnostic product (Rashad and Sunil, 2026). The reference is the KSDMA station-interpolated analysis, and point verification uses 108 common station pairs. An ECMWF global forecast is shown as an external spatial benchmark and is not included in the station statistics.

\begin{figure}[!htbp]
\centering
\includegraphics[width=1.00\textwidth]{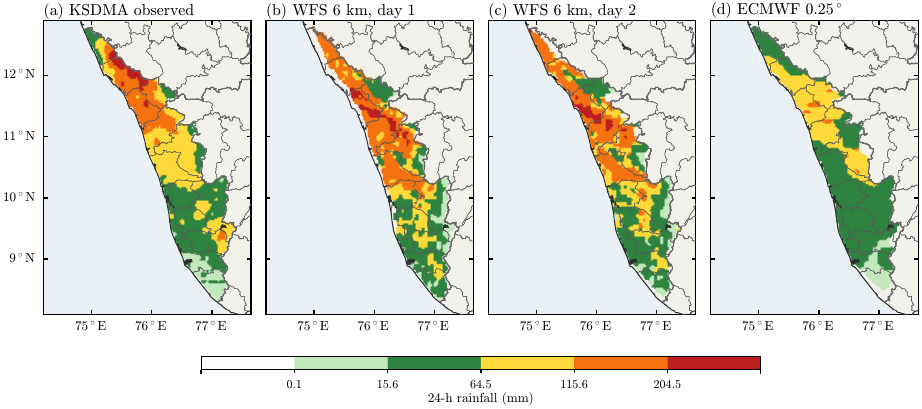}
\caption{24-hour rainfall over Kerala ending 08:30~IST 2 August 2026: (a) KSDMA station-interpolated analysis, (b, c) WFS 6~km day-1 and day-2 forecasts and (d) ECMWF forecast for the same period. All panels use the IMD categories. Redrawn from the operational product graphics: colour categories were digitised onto a regular latitude--longitude grid and are plotted on a common colour scale, so that equal colours denote equal amounts; category boundaries are those of each source product.}\label{fig:o17}
\end{figure}

Both WFS forecasts reproduce the Ghats-aligned heavy-rainfall corridor from Kasaragod through Kannur, Kozhikode and Malappuram, and retain very heavy (115.6–204.4~mm) and extremely heavy ($>$204.4~mm) cores over the north, where the observed maxima lie (Fig.~\ref{fig:o17}). The decrease to moderate rainfall south of Ernakulam is captured consistently at both leads. The ECMWF forecast captures the wet spell but does not exceed the heavy category (64.5–115.5~mm) anywhere, although very heavy and extremely heavy totals were observed across Kannur, Wayanad and Kozhikode. Individual WFS cores differ in position and width from the analysed maxima, and this displacement is the principal source of point error.

\begin{table}[!htbp]
\centering\small
\caption{Continuous scores at 108 station pairs.}\label{tab:12}
\begin{tabular}{@{}lccc@{}}
\toprule
WFS product & RMSE (mm) & MAE (mm) & Mean bias (mm) \\
\midrule
6~km operational & \textbf{72.7} & \textbf{55.1} & $-$24.1 \\
4~km diagnostic & 149.6 & 119.9 & \textbf{$-$9.7} \\
\bottomrule
\end{tabular}
\end{table}

\begin{figure}[!htbp]
\centering
\includegraphics[width=1.00\textwidth]{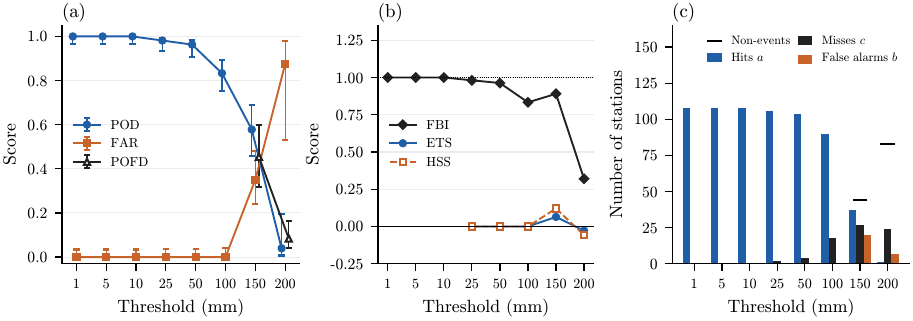}
\caption{Categorical verification of the 6~km operational product at 108 KSDMA stations, 24 hours ending 08:30~IST 2 August 2026. (a) POD, FAR and POFD with Wilson 95\% confidence intervals; (b) frequency bias index (FBI), equitable threat score (ETS) and Heidke skill score (HSS); (c) contingency counts and number of observed non-events. POFD, ETS and HSS are undefined or zero below 150~mm, where there are no observed non-events.}\label{fig:o18}
\end{figure}

\begin{figure}[!htbp]
\centering
\includegraphics[width=1.00\textwidth]{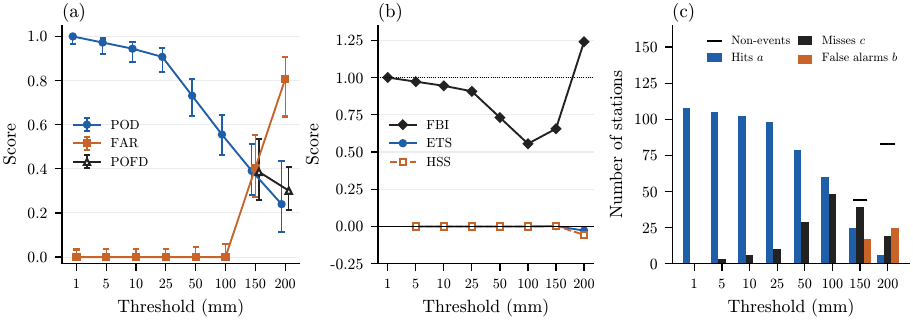}
\caption{As Fig.~\ref{fig:o18}, for the 4~km diagnostic product.}\label{fig:o19}
\end{figure}

\begin{table}[!htbp]
\centering\small
\caption{Categorical scores by threshold, computed from the contingency counts in Figs.~\ref{fig:o18}--\ref{fig:o19} (hits a, misses c, false alarms b).}\label{tab:13}
\begin{tabular}{@{}lcccccc@{}}
\toprule
Threshold & Product & a / c / b & POD & FAR & CSI & FBI \\
\midrule
50~mm & 6~km & 104 / 4 / 0 & \textbf{0.96} & 0.00 & \textbf{0.96} & 0.96 \\
50~mm & 4~km & 79 / 29 / 0 & 0.73 & 0.00 & 0.73 & 0.73 \\
100~mm & 6~km & 90 / 18 / 0 & \textbf{0.83} & 0.00 & \textbf{0.83} & 0.83 \\
100~mm & 4~km & 60 / 48 / 0 & 0.56 & 0.00 & 0.56 & 0.56 \\
150~mm & 6~km & 37 / 27 / 20 & \textbf{0.58} & \textbf{0.35} & \textbf{0.44} & \textbf{0.89} \\
150~mm & 4~km & 25 / 39 / 17 & 0.39 & 0.40 & 0.31 & 0.66 \\
200~mm & 6~km & 1 / 24 / 7 & 0.04 & 0.88 & 0.03 & 0.32 \\
200~mm & 4~km & 6 / 19 / 25 & \textbf{0.24} & \textbf{0.81} & \textbf{0.12} & 1.24 \\
\bottomrule
\end{tabular}
\end{table}

\begin{figure}[!htbp]
\centering
\includegraphics[width=1.00\textwidth]{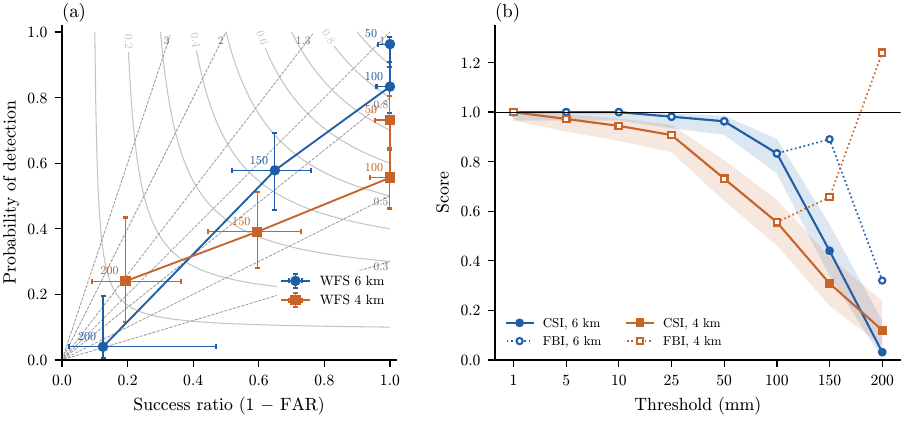}
\caption{Categorical skill of the WFS 6~km and 4~km products at 108 KSDMA stations, 24 hours ending 08:30~IST 2 August 2026, computed from the contingency counts of Table~\ref{tab:13}. (a) Performance diagram for thresholds of 50--200~mm (labels in mm); grey curves are CSI isolines and dashed lines frequency bias; error bars give Wilson 95\% confidence intervals for POD and success ratio. (b) CSI (with 95\% interval, shaded) and FBI as functions of threshold.}\label{fig:kperf}
\end{figure}

The scores are summarised in a performance diagram in Fig. \ref{fig:kperf}. Several features of the scores require interpretation:

\begin{itemize}
\item \textbf{Sample characteristics.} At 100~mm, hits and misses sum to 108; every gauge in the sample exceeded 100~mm. Below this threshold there are no observed non-events, so FAR is zero by construction and the scores measure detection only. Discrimination is tested at 150~mm (64 events, 44 non-events) and 200~mm (25 events).
\item \textbf{6~km product.} At 150~mm the 6~km product attains CSI 0.44 with FBI 0.89, forecasting the area above 150~mm with nearly the observed frequency.
\item \textbf{4~km product.} At 200~mm the 4~km product forecasts extreme totals with approximately the observed frequency (FBI 1.24, against 0.32 at 6~km) and achieves four times the CSI (0.12 against 0.03). Many of its extreme cores lie a few grid lengths from the gauges that recorded them, which increases its RMSE through the double penalty (Section~\ref{sec:3.3}).
\item \textbf{Equitable threat score.} With 59\% of gauges exceeding 150~mm and compact maxima, the number of hits expected by chance is large. ETS is accordingly close to zero at 150–200~mm for both products (0.06 and 0.00 at 150~mm; $-$0.03 at 200~mm). Neighbourhood scores are required to quantify the value of the 4~km product.
\item \textbf{Regime-dependent bias.} WFS is too dry in this event ($-$24~mm at 6~km), whereas it was too wet over Mumbai on 5 July. A bias whose sign varies between regimes is the type of error that regional calibration and post-processing are designed to remove.
\end{itemize}

\subsubsection{Comparison with ECMWF}\label{sec:4.6.1}

\begin{figure}[!htbp]
\centering
\includegraphics[width=1.00\textwidth]{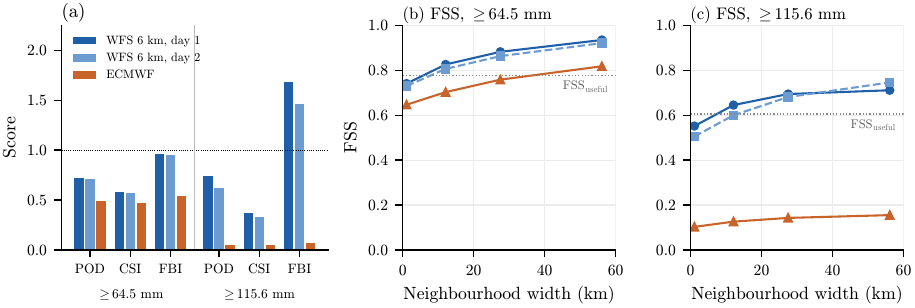}
\caption{WFS and ECMWF verified against the KSDMA analysis on a common 0.01$^\circ$ grid over Kerala, 24 hours ending 08:30~IST 2 August 2026 (Fig.~\ref{fig:o17}). (a) POD, CSI and frequency bias at the heavy ($\geq$64.5~mm) and very heavy ($\geq$115.6~mm) thresholds; (b, c) fractions skill score as a function of neighbourhood width, with the useful-skill level $0.5+f_0/2$ (dotted). Fields reconstructed from the category maps.}\label{fig:kecm}
\end{figure}

To compare WFS with ECMWF on a common footing, the KSDMA analysis and the three forecasts of Fig.~\ref{fig:o17} were placed on a common 0.01$^\circ$ grid over Kerala (32 059 land points) and verified with multi-category, threshold and neighbourhood scores (Table~\ref{tab:14}, Fig. \ref{fig:kecm}). Because the fields were reconstructed from the category maps, amounts are resolved to IMD category only.

\begin{table}[!htbp]
\centering\small
\caption{Gridded verification against the KSDMA analysis, 24~h ending 08:30 IST 2 August 2026. FSS at a 25~km neighbourhood; category bias is the mean forecast-minus-observed IMD category.}\label{tab:14}
\begin{tabularx}{\textwidth}{@{}>{\raggedright\arraybackslash}Xlll@{}}
\toprule
Score & WFS 6~km, day 1 & WFS 6~km, day 2 & ECMWF \\
\midrule
CSI, $\geq$64.5~mm & \textbf{0.59} & 0.57 & 0.48 \\
FBI, $\geq$64.5~mm & \textbf{0.97} & 0.96 & 0.54 \\
CSI, $\geq$115.6~mm & \textbf{0.38} & 0.34 & 0.05 \\
POD, $\geq$115.6~mm & \textbf{0.74} & 0.62 & 0.06 \\
FSS (25~km), $\geq$64.5~mm & \textbf{0.88} & 0.86 & 0.76 \\
FSS (25~km), $\geq$115.6~mm & \textbf{0.69} & 0.68 & 0.14 \\
Mean category bias & \textbf{$-$0.03} & \textbf{$-$0.03} & $-$0.56 \\
Category agreement (exact / $\pm$1) & 0.34 / 0.82 & 0.38 / 0.84 & \textbf{0.46 / 0.89} \\
\bottomrule
\end{tabularx}
\end{table}

At the thresholds that trigger heavy-rainfall warnings WFS is clearly superior. ECMWF forecasts heavy rainfall over only 54\% of the observed heavy-rainfall area and very heavy rainfall over 8\% of the observed area, so its CSI at $\geq$115.6~mm (0.05) is an order of magnitude below that of WFS (0.38). WFS reproduces the area of heavy rainfall almost exactly (FBI 0.97) and its heavy and very heavy rainfall are both skilful (FSS above the useful value 0.5 + $f_0$/2) at neighbourhoods of ~10~km and larger; ECMWF never reaches useful skill for very heavy rainfall at any scale. WFS over-forecasts the very heavy area (FBI 1.69) and, like ECMWF, misses the isolated $>$204.5~mm cores at grid scale. ECMWF scores higher on exact category agreement only because its smooth moderate-to-heavy field matches the extensive moderate-rainfall area of southern and central Kerala; this does not translate into warning skill. The day-2 WFS forecast is almost as skilful as day 1, which indicates that the advantage arises from the representation of Ghats rainfall processes rather than from a fortunate initial state.

\begin{table}[!htbp]
\centering\small
\caption{Context from published verification studies over Kerala and India. Values are not directly comparable, because samples, grids and thresholds differ.}\label{tab:15}
\begin{tabularx}{\textwidth}{@{}>{\raggedright\arraybackslash}X>{\raggedright\arraybackslash}X>{\raggedright\arraybackslash}X@{}}
\toprule
Study or system & Principal result & Interpretation \\
\midrule
WFS 6~km, this event & RMSE 72.7~mm; POD 0.83 at 100~mm; CSI 0.44 at 150~mm & Low bulk error and strong heavy-rainfall detection; dry bias; limited skill at 200~mm \\
WFS 4~km, this event & RMSE 149.6~mm; POD 0.24 and CSI 0.12 at 200~mm & Retains localised extremes; larger displacement-sensitive error \\
Nitha et al. (2025): six global models, Kerala, 2018–2022 monsoons, 0.25$^\circ$ & JMA lowest day-1 domain-mean RMSE (14.73~mm); ECMWF high POD, FAR $\sim$0.41, highest ETS & Multi-season gridded benchmark; not directly comparable with event-level station scores \\
Mandal et al. (2007): Indian monsoon regions & Categorical skill decreases with threshold, particularly in wetter regimes & Consistent with the threshold dependence of the WFS scores \\
\bottomrule
\end{tabularx}
\end{table}

For operational purposes, the 6~km product constitutes the more robust Kerala-wide baseline, with half the bulk error of the 4~km product and high detection through 100~mm. The 4~km product is best employed as an extreme-rainfall diagnostic layer that retains localised peaks smoothed at 6~km. For flood and landslide warning this supports a multi-scale approach: regional guidance from the 6~km product, refinement of localised extreme risk from finer-resolution guidance, and nowcasting updates as the event approaches.

\subsection{Solar irradiance and plant power}\label{sec:4.7}

Pavagada (Karnataka, a park of approximately 2~GW) and Noorsar (Rajasthan) represent the southern-peninsula and Thar Desert solar regimes. WFS plane-of-array irradiance forecasts were verified against plant pyranometers over eight periods between August 2024 and June 2025, and a plant-level power forecast was compared with a commercial forecast at Kharda.

\begin{figure}[!htbp]
\centering
\includegraphics[width=1.00\textwidth]{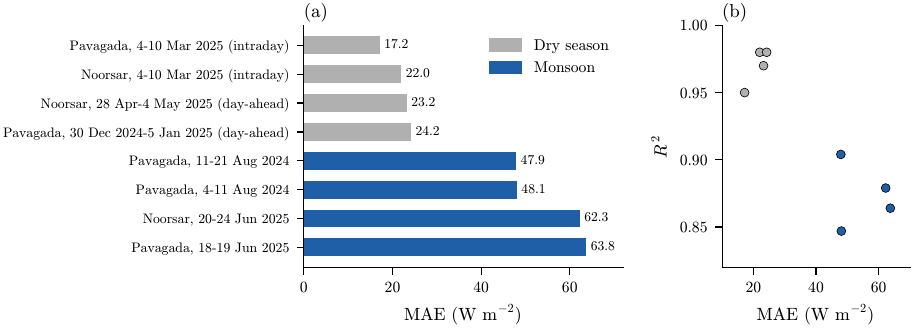}
\caption{Verification scores of WFS plane-of-array irradiance forecasts at Pavagada and Noorsar, 2024--2025, computed over all time steps. (a) Mean absolute error by verification period; dry-season periods in grey and monsoon periods in blue. (b) Mean absolute error against coefficient of determination $R^2$ for the same periods.}\label{fig:o20}
\end{figure}

\subsubsection{Dry season}\label{sec:4.7.1}

\begin{figure}[!htbp]
\centering
\includegraphics[width=1.00\textwidth]{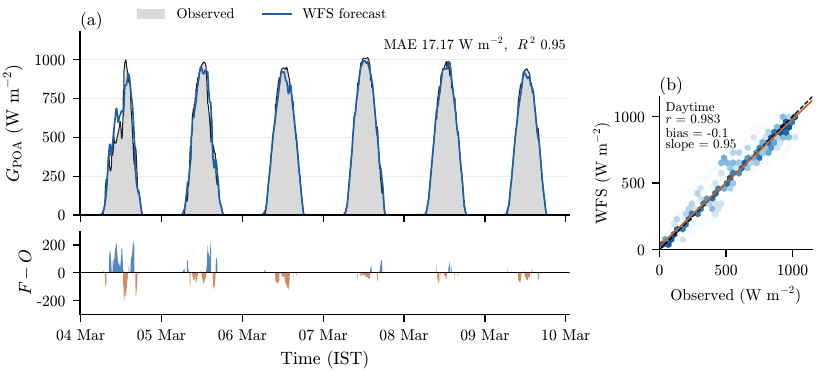}
\caption{Intraday plane-of-array irradiance at Pavagada, 4--10 March 2025; $R^2$ 0.95, MAE 17.17~W\,m$^{-2}$. (a) Upper panel: observed (grey shading) and WFS (blue) irradiance; lower panel: forecast error $F-O$ (blue, over-forecast; orange, under-forecast). (b) Daytime forecast--observation density with the 1:1 line (dashed) and least-squares fit (orange); the daytime statistics shown are computed from the digitised series. Series redrawn by digitisation of the plant verification graphic; the scores quoted were computed from the original data.}\label{fig:o21}
\end{figure}

\begin{figure}[!htbp]
\centering
\includegraphics[width=1.00\textwidth]{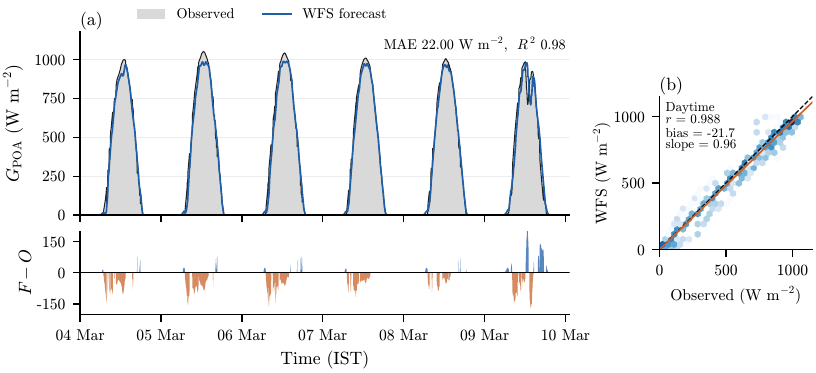}
\caption{As Fig.~\ref{fig:o21}, for Noorsar. $R^2$ 0.98, MAE 22.00~W\,m$^{-2}$.}\label{fig:o22}
\end{figure}

\begin{figure}[!htbp]
\centering
\includegraphics[width=1.00\textwidth]{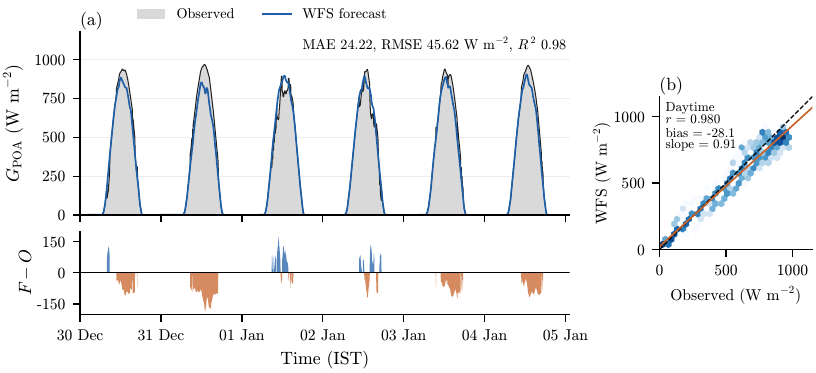}
\caption{Day-ahead plane-of-array irradiance at Pavagada, 30 December 2024 -- 5 January 2025: panel layout as in Fig.~\ref{fig:o21}. MAE 24.22~W\,m$^{-2}$, RMSE 45.62~W\,m$^{-2}$, $R^2$ 0.98.}\label{fig:o23}
\end{figure}

\begin{figure}[!htbp]
\centering
\includegraphics[width=1.00\textwidth]{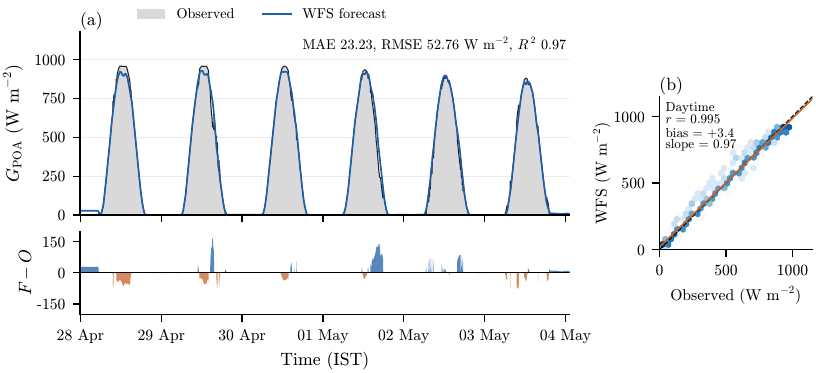}
\caption{As Fig.~\ref{fig:o23}, for Noorsar, 28 April -- 4 May 2025. MAE 23.23~W\,m$^{-2}$, RMSE 52.76~W\,m$^{-2}$, $R^2$ 0.97.}\label{fig:o24}
\end{figure}

In the dry season, intraday forecasts attain MAE of 17–22 W\,m$^{-2}$ with $R^2$ of 0.95–0.98 (Figs.~\ref{fig:o21}--\ref{fig:o22}). Day-ahead forecasts reproduce sunrise, sunset and the daily peak to within approximately 10\% at both plants (Figs.~\ref{fig:o23}--\ref{fig:o24}). At Pavagada the principal error is a consistent midday underestimate of 50–80 W\,m$^{-2}$, a systematic bias that is amenable to correction. At Noorsar a single afternoon cloud event on 4 May was not forecast.

\subsubsection{Monsoon}\label{sec:4.7.2}

\begin{figure}[!htbp]
\centering
\includegraphics[width=1.00\textwidth]{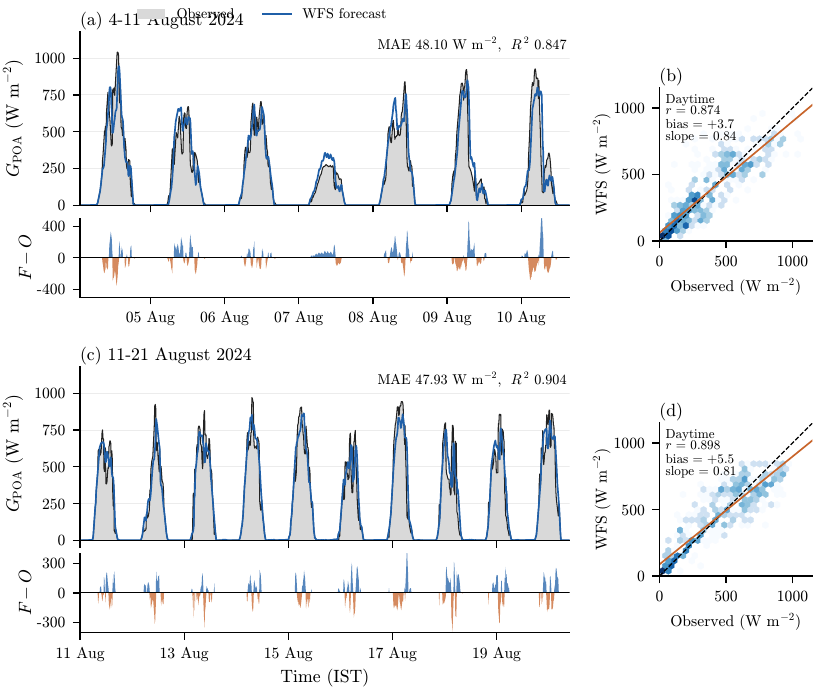}
\caption{Pavagada plane-of-array irradiance during the monsoon: (a) 4--11 August 2024 ($R^2$ 0.847, MAE 48.10~W\,m$^{-2}$) and (b) 11--21 August 2024 ($R^2$ 0.904, MAE 47.93~W\,m$^{-2}$). Panel layout as in Fig.~\ref{fig:o21}.}\label{fig:o25}
\end{figure}

\begin{figure}[!htbp]
\centering
\includegraphics[width=1.00\textwidth]{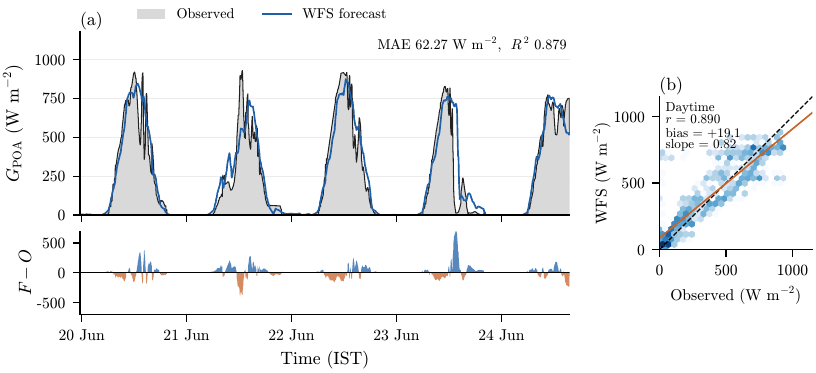}
\caption{Noorsar plane-of-array irradiance, 20--24 June 2025; panel layout as in Fig.~\ref{fig:o21}. $R^2$ 0.879, MAE 62.27~W\,m$^{-2}$.}\label{fig:o26}
\end{figure}

\begin{figure}[!htbp]
\centering
\includegraphics[width=1.00\textwidth]{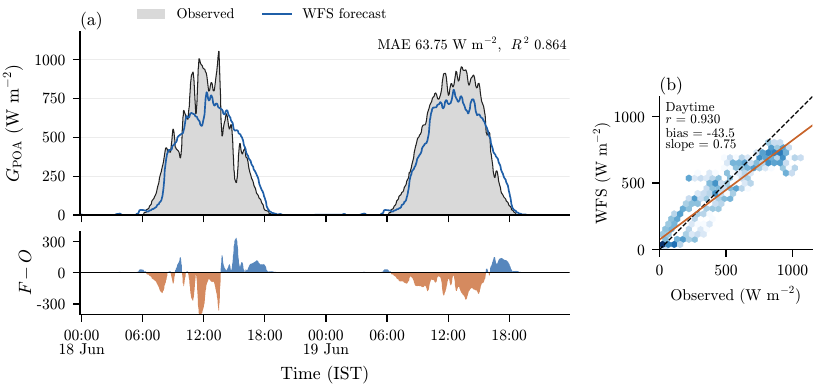}
\caption{Pavagada plane-of-array irradiance, 18--19 June 2025; panel layout as in Fig.~\ref{fig:o21}. $R^2$ 0.864, MAE 63.75~W\,m$^{-2}$.}\label{fig:o27}
\end{figure}

\begin{figure}[!htbp]
\centering
\includegraphics[width=\textwidth]{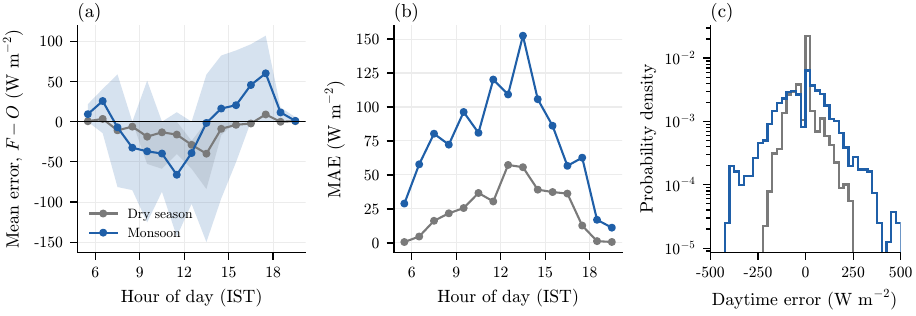}
\caption{Diurnal structure of WFS irradiance errors, pooled over the four dry-season periods (grey) and the four monsoon periods (blue) of Figs.~\ref{fig:o21}--\ref{fig:o27}. (a) Mean error $F-O$ by hour of day, with the interquartile range shaded; (b) mean absolute error by hour of day; (c) probability density of daytime errors (logarithmic ordinate). Computed from the digitised series.}\label{fig:soldiur}
\end{figure}

Under broken monsoon cloud, variability is considerably larger and MAE increases to 48–64 W\,m$^{-2}$ (Figs.~\ref{fig:o25}--\ref{fig:o27}). At Pavagada in August 2024 the forecast reproduces most individual cloud-induced reductions. At Noorsar on 23 June 2025 (Fig.~\ref{fig:o26}), observed irradiance fell from approximately 700 to 20 W\,m$^{-2}$ within one hour, while the forecast remained near 700 W\,m$^{-2}$ and followed one interval later; this reflects the response time of the short-range update. At Pavagada on 18–19 June (Fig.~\ref{fig:o27}), the forecast rises approximately one hour after observed sunrise and declines approximately one hour after sunset. This uniform shift is characteristic of a difference in timestamp convention (UTC or IST, period-beginning or period-ending) rather than of a meteorological error, and its correction would reduce the MAE substantially. All scores include night-time hours (Section~\ref{sec:3.4}), and daytime-only MAE is correspondingly higher. The diurnal structure of the errors (Fig. \ref{fig:soldiur}) differs between regimes. In the dry season the hourly mean error lies between approximately $-$40 and +10 W\,m$^{-2}$, with the largest underestimate at 12:00–14:00 IST, and the hourly MAE peaks near 55 W\,m$^{-2}$ around solar noon. Under monsoon cloud the mean error is negative from 08:00 to 13:00 IST (to about $-$65 W\,m$^{-2}$) and positive from 14:00 to 18:00 IST (to about +60 W\,m$^{-2}$), the signature of a forecast that lags the observed diurnal cycle, and the hourly MAE exceeds 100 W\,m$^{-2}$ between 11:00 and 15:00 IST, peaking near 150 W\,m$^{-2}$; the daytime error distribution also has markedly heavier tails. Both features point to the timing of cloud onset and to timestamp alignment as the principal targets for improvement.

\subsubsection{Plant power: Kharda, 14–20 April 2025}\label{sec:4.7.3}

\begin{figure}[!htbp]
\centering
\includegraphics[width=1.00\textwidth]{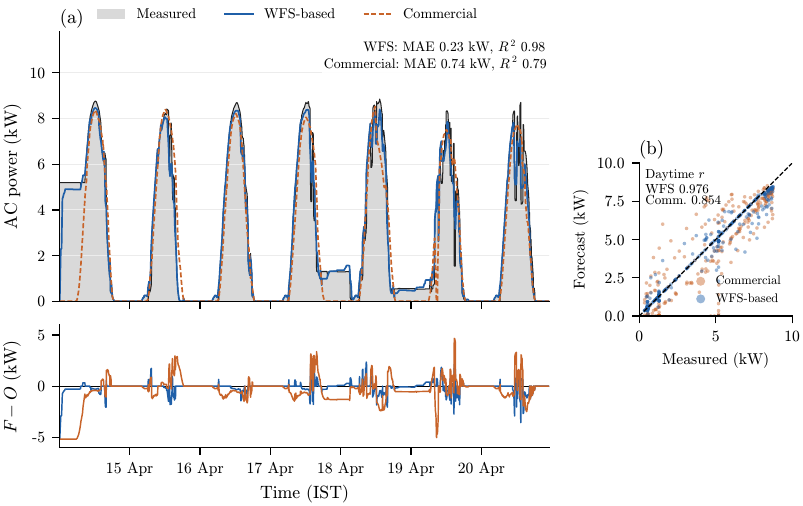}
\caption{AC power at the Kharda site, 14--20 April 2025. (a) Upper panel: measurements (grey shading), WFS-based forecast (blue) and a commercial forecast (orange, dashed); lower panel: forecast error $F-O$ of each forecast. (b) Daytime forecast against measurement for both forecasts, with the 1:1 line. WFS: MAE 0.23~kW, $R^2$ 0.98. Commercial forecast: MAE 0.74~kW, $R^2$ 0.79. Series redrawn by digitisation of the plant verification graphic; the scores quoted were computed from the original data.}\label{fig:o28}
\end{figure}

On 15, 17 and 19–20 April the measured output falls sharply around midday as cloud passes. The WFS-based forecast reproduces the timing and depth of most of these reductions, whereas the commercial forecast remains close to a clear-sky profile. The measured series contains non-zero values at night on three occasions (approximately 5.2~kW before sunrise on 14 April, 1.3~kW overnight on 17–18 April and 0.55~kW overnight on 18–19 April), which are attributable to logger gap-filling. The WFS-based forecast follows these values, indicating that recent measurements enter the power model. These values increase the MAE of the commercial forecast by approximately 0.3~kW. An adjustment for this effect leaves WFS with approximately half the error of the commercial forecast (about 0.2~kW against 0.4~kW). Daytime-only scores on quality-controlled data are recommended for formal reporting.

\subsection{Cross-case synthesis}\label{sec:4.8}

\begin{table}[!htbp]
\centering\footnotesize
\caption{Summary of results by case.}\label{tab:16}
\begin{tabularx}{\textwidth}{@{}>{\raggedright\arraybackslash}X>{\raggedright\arraybackslash}X>{\raggedright\arraybackslash}X>{\raggedright\arraybackslash}X>{\raggedright\arraybackslash}X>{\raggedright\arraybackslash}X@{}}
\toprule
Case & Regime & Mode & Evidence & Principal strength & Principal error \\
\midrule
Kerala, Aug 2018 & Orographic, Western Ghats & Retrospective & $r$ 0.72, NSE 0.52, bias +8\%, RMSE 36.5~mm\,day$^{-1}$ (7–10 Aug); $r$ 0.44, bias $-$6.7~mm\,day$^{-1}$ (14–18 Aug) & Northern maximum and Ghats banding & Orographic maximum displaced slightly northward and upslope \\
Himachal Pradesh, 9–11 Jul 2023 & Western disturbance with monsoon, complex terrain & Retrospective & Comparison with IMD gridded analysis & Extent, position and intensity of the peak-day core & Core narrowed and displaced south-eastward on 10–11 Jul \\
Mumbai, 5–10 Jul 2026 & Offshore trough, urban coast & Operational, 24~h & 16-station totals; category agreement at $\sim$119 gauges & Domain maximum within $\sim$3\% on 5 Jul; same or adjacent category on 6–10 Jul; end of spell & +36~mm (+21\%) station bias on 5 Jul; early onset \\
Palghar–Mumbai, 22–23 Jul 2026 & Northern Konkan extreme & Operational, day 1 & Field reports; IMD and municipal totals & Extreme corridor over Dahanu–Talasari & Mumbai city one to two categories high \\
Kerala, 16 Jun–21 Jul 2026 & Onset and active monsoon & Operational, 24~h & Comparison with KSDMA; IMD-GFS and NCMRWF-Midhuna & Sharper structure than IMD-GFS; correct north–south gradient & Core displacement of 30–80~km; one-category bias on light-rain days \\
Kerala, 31 Jul–2 Aug 2026 & Ghats-anchored extreme, maxima $>$350~mm & Operational, 6~km and 4~km & 108 stations: RMSE 72.7~mm, POD 0.83 at 100~mm, CSI 0.44 at 150~mm & Heavy-rainfall detection at near-observed frequency; extreme cores absent from ECMWF & $-$24~mm bias at 6~km; displacement of 200~mm extremes \\
Solar, 2024–2025 & Clear sky and monsoon cloud & Intraday, day-ahead, plant power & MAE 17–64 W\,m$^{-2}$, $R^2$ 0.85–0.98; Kharda 0.23 against 0.74~kW & Diurnal profile, dry-season peaks, cloud-induced reductions & Midday underestimate; lag at cloud onset; timestamp offset \\
\bottomrule
\end{tabularx}
\end{table}

Two patterns are common to the cases. First, in every rainfall case the area of greatest impact was correctly identified, whereas amounts in surrounding areas were at times too high or too low. For impact-based warning, which is issued by district or ward, correct location is the more valuable property, and amount bias is a calibration target (Section~\ref{sec:5.2}). Second, skill is highest where rainfall is anchored to terrain or to a persistent coastal convergence zone (Western Ghats, Konkan, Himachal Pradesh). It is lower where rainfall depends on the precise track of a mesoscale system (central Kerala in June; Mumbai city on 22–23 July), which is more sensitive to initial-condition error.

\section{Discussion}\label{sec:5}

\subsection{Added value of WFS}\label{sec:5.1}

Three properties recur across cases. (i) \textbf{Placement of orographic and coastal extremes}: WFS located the maxima over Kerala (2018, 2026), Himachal Pradesh (2023) and Palghar (2026) that 0.25$^\circ$ and 12~km products missed or smeared, which is the property that matters for district- and taluka-level warnings. (ii) \textbf{Upper-tail intensity}: WFS reaches the very heavy and extremely heavy categories where GFS, ERA5 and ECMWF remain light-to-heavy (2018 bias $-$34\% $\rightarrow$ +8\%). (iii) \textbf{Timing}: over Mumbai the forecast followed the observed onset, peak and cessation across 5–10 July.

The ECMWF comparison (Section~\ref{sec:4.6}.1) isolates the source of this value. ECMWF assimilates far more observations globally than WFS, yet underpredicted the Kerala event by about half a category on average and almost entirely missed the very heavy area. The WFS gain is therefore not a matter of data volume. Three factors are consistent with the results: (a) \textbf{customised physics}, which allows convection and microphysics to produce the observed orographic intensification on the windward Ghats rather than spreading rainfall over the lowlands, as shown by the sensitivity of the 2018 scores to the candidate configurations (Fig.~\ref{fig:o3}); (b) \textbf{regional initial conditions}, whose influence is seen in the correct timing of Mumbai onset and cessation and in the day-1 placement of the Palghar core; and (c) \textbf{resolution} sufficient to represent the Ghats escarpment and the Mumbai coastline. Resolution alone is not sufficient: the 4~km product has twice the RMSE of the 6~km operational product (Table~\ref{tab:12}).

\subsection{Rainfall-amount bias and its correction}\label{sec:5.2}

Amount biases of approximately one IMD category occur in several cases. They are positive in some regimes (Mumbai on 5 and 22–23 July; central Kerala in June) and negative in others (northern Kerala, 31 July – 2 August, $-$24~mm). The dependence of the sign on regime points to calibration rather than a single structural error.

\begin{table}[!htbp]
\centering\small
\caption{Candidate sources of amount bias.}\label{tab:17}
\begin{tabularx}{\textwidth}{@{}>{\raggedright\arraybackslash}X>{\raggedright\arraybackslash}X>{\raggedright\arraybackslash}X>{\raggedright\arraybackslash}X@{}}
\toprule
Candidate source & Mechanism & Diagnostic test & Remedy \\
\midrule
Convective-scale representation & At 4–9~km deep convection is partly resolved, which can lead to over- or under-production of rainfall & Comparison of biased cells across the 4, 6 and 9~km products & Regional recalibration \\
Rainfall-production efficiency & The rate of conversion of condensate to surface rainfall controls amount and concentration in cores & Re-run of biased cases with candidate configurations (as in Fig.~\ref{fig:o3}) & Selection by observation-based scoring for each region \\
Moisture analysis & Excess or deficit of precipitable water in the analysis scales rainfall amount & Analysed precipitable water against GNSS receivers & Revision of moisture observation weighting \\
Urban surface & Urban heating and roughness enhance low-level convergence over Mumbai & Simulations with and without urban land-use representation for 5–10 July & Calibration of urban land-use parameters \\
\bottomrule
\end{tabularx}
\end{table}

The representativeness argument of Section~\ref{sec:3.3} is relevant. In convective rainfall a 9~km cell average should lie below most gauge values within it; where the cell exceeds most gauges, as over Mumbai on 5 and 22–23 July, the bias is genuine. Pending recalibration, quantile mapping can remove most of the amount bias without relocating rainfall. Each forecast value $f$ is replaced by the observed value at the same cumulative probability:

\begin{equation}
f^{*} = F_O^{-1}\big(F_F(f)\big)
\end{equation}

where $F_F$ and $F_O$ are the forecast and observed cumulative distributions over a training season, fitted by region and rainfall category. As the transformation preserves the rank of each value, it retains the location skill identified above.

\subsection{Limitations}\label{sec:5.3}

\begin{itemize}
\item \textbf{Verification depth.} Apart from Tables~\ref{tab:4}, \ref{tab:5}, \ref{tab:12} and \ref{tab:13} and the solar scores, rainfall agreement is assessed by category rather than by computed scores. Each case is a selected event, and the results constitute event-level evidence rather than climatological skill.
\item \textbf{Displacement.} Displacement of individual rainfall cores by 30–80~km remains common (Kerala, 17 June and 1–2 August; Himachal Pradesh, 11 July). Neighbourhood verification will quantify how much of the point error this explains.
\item \textbf{Observation quality.} Some MCGM gauges report near-zero totals beside neighbours exceeding 100~mm, and some solar records contain gap-filled or saturated values. A formal quality-control step will precede future scoring.
\item \textbf{Solar metrics} include night-time hours and are not yet referenced to a persistence baseline; both raise the apparent skill.
\item \textbf{Post-processing.} The separate contribution of AI/ML post-processing could not be isolated, as raw and post-processed products were not archived at identical stations and lead times.
\end{itemize}

\subsection{Ongoing work}\label{sec:5.4}

A season-long (June–September 2026) benchmark against IFS, AIFS, GFS, UM and the Bharat Forecast System, with neighbourhood scores (FSS) at 10–50~km, daytime-only solar verification against smart persistence, and release of a five-year retrospective forecast archive for independent reproduction.

\section{Conclusions}\label{sec:6}

This first operational verification of WFS, based primarily on real-time forecasts issued during the 2026 monsoon for Mumbai, the Palghar coast and Kerala, shows that:

\begin{enumerate}
\item WFS outperforms global baselines on the Kerala 2018 floods ($r$ 0.72 vs 0.38; NSE 0.52 vs $-$0.08; bias +8\% vs $-$34\%; RMSE $-$41\%).
\item For the Kerala extreme of 31 July – 2 August 2026, the 6~km real-time product detected 96\% of stations above 50~mm and 83\% above 100~mm without false alarms (CSI 0.44 at 150~mm), and outperformed ECMWF at the warning thresholds (CSI 0.38 vs 0.05 and 25-km FSS 0.69 vs 0.14 at $\geq$115.6~mm; category bias $-$0.03 vs $-$0.56).
\item Over Mumbai the 24-h maximum on 5 July 2026 was forecast within 3\%, most of ~119 gauges fell in the same or adjacent IMD category on 6–10 July, and the Palghar extreme of 22–23 July was located one day ahead.
\item Dry-season irradiance MAE was 17–24 W\,m$^{-2}$ ($R^2$ 0.95–0.98), and plant-level power MAE was one-third of a commercial forecast.
\end{enumerate}

The gain over global guidance comes from the combination of customised physics and regional initial-condition assimilation, not from resolution alone. The remaining errors—a regime-dependent amount bias of about one IMD category and 30–80~km core displacement—are systematic and are being removed by regional recalibration of the physics suite and quantile mapping.

\section*{Data availability}\addcontentsline{toc}{section}{Data availability}

WFS forecasts for all cases are archived by WeatherEx.ai and are available for research use on request (info@experiqs.tech). CHIRPS, IMERG and ERA5 are publicly available from their providers. MCGM, KSDMA and plant observations are the property of their respective owners.

\section*{Declaration of interest}\addcontentsline{toc}{section}{Declaration of interest}

WFS is developed and operated by WeatherEx.ai, Experiqs Pvt. Ltd., by whom the authors are employed. Independent multi-season verification is recommended before the event-level results reported here are interpreted as climatological performance.

\section*{Acknowledgements}\addcontentsline{toc}{section}{Acknowledgements}

The authors acknowledge the Municipal Corporation of Greater Mumbai, the Kerala State Disaster Management Authority and the India Meteorological Department for the observations used in this study.

\section*{References}\addcontentsline{toc}{section}{References}
\begin{refs}
\item Ebert, E. E. (2008). Fuzzy verification of high-resolution gridded forecasts: a review and proposed framework. \emph{Meteorological Applications}, 15, 51–64.
\item Funk, C., et al. (2015). The climate hazards infrared precipitation with stations — a new environmental record for monitoring extremes. \emph{Scientific Data}, 2, 150066.
\item Hersbach, H., et al. (2020). The ERA5 global reanalysis. \emph{Quarterly Journal of the Royal Meteorological Society}, 146, 1999–2049.
\item Huffman, G. J., et al. (2019). GPM IMERG Final Precipitation L3 Half Hourly 0.1$^\circ$ $\times$ 0.1$^\circ$ V06. NASA GES DISC.
\item India Meteorological Department (2018). Report on the Exceptionally Heavy Rainfall over Kerala during 1st–19th August 2018. Ministry of Earth Sciences, Government of India.
\item Mandal, V., De, U. K., and Basu, B. K. (2007). Precipitation forecast verification of the Indian summer monsoon with intercomparison of three diverse regions. \emph{Weather and Forecasting}, 22, 428–443. \url{https://doi.org/10.1175/WAF1010.1}
\item Ministry of Earth Sciences (2025). Parliament question: Bharat Forecast System. PIB, 23 July 2025. \href{https://www.moes.gov.in/sites/default/files/PIB2147258.pdf}{Link}
\item Murphy, A. H. (1988). Skill scores based on the mean square error and their relationships to the correlation coefficient. \emph{Monthly Weather Review}, 116, 2417–2424.
\item Nash, J. E., and Sutcliffe, J. V. (1970). River flow forecasting through conceptual models, part I — a discussion of principles. \emph{Journal of Hydrology}, 10, 282–290.
\item Nitha, V., Pramada, S. K., Praseed, N. S., and Sridhar, V. (2025). Performance evaluation of numerical weather prediction models in forecasting rainfall events in Kerala, India. \emph{Atmosphere}, 16(4), 372. \url{https://doi.org/10.3390/atmos16040372}
\item Pai, D. S., et al. (2014). Development of a new high spatial resolution (0.25$^\circ$ $\times$ 0.25$^\circ$) long period (1901–2010) daily gridded rainfall data set over India. \emph{Mausam}, 65, 1–18.
\item Rashad, P. E., and Sunil, A. (2026). Performance evaluation of the WeatherEx Forecasting System (WFS) for extreme monsoon rainfall over Kerala, 31 July – 2 August 2026. arXiv:2608.08563.
\item Roberts, N. M., and Lean, H. W. (2008). Scale-selective verification of rainfall accumulations from high-resolution forecasts of convective events. \emph{Monthly Weather Review}, 136, 78–97.
\item Wilks, D. S. (2011). \emph{Statistical Methods in the Atmospheric Sciences}, 3rd ed. Academic Press.
\end{refs}

\paragraph{Event reports cited.} \href{https://www.newsx.com/india/mumbai-breaks-july-rainfall-average-in-just-7-days-despite-el-nino-heres-why-246212/}{NewsX, 8 July 2026}; \href{https://www.businesstoday.in/amp/india/story/mumbai-rains-red-alert-remains-as-300-mm-rain-batters-city-bmc-urges-residents-to-stay-safe-541039-2026-07-05}{Business Today, 5 July 2026}; \href{https://www.freepressjournal.in/mumbai/palghar-rains-891-evacuated-schools-shut-ndrf-deployed-as-flood-threat-intensifies}{Free Press Journal, 23 July 2026}; \href{https://www.goodreturns.in/news/mumbai-rains-imd-yellow-alert-in-mumbai-thane-on-july-24-school-holiday-palghar-100-trains-cancelled-1524075.html}{Goodreturns, July 2026}

\appendix
\section{IMD rainfall categories}\label{app:a}

\begin{center}\small
\begin{tabular}{@{}ll@{}}
\toprule
Category & 24-hour rainfall (mm) \\
\midrule
Very light & 0.1–2.4 \\
Light & 2.5–15.5 \\
Moderate & 15.6–64.4 \\
Heavy & 64.5–115.5 \\
Very heavy & 115.6–204.4 \\
Extremely heavy & $\geq$ 204.5 \\
\bottomrule
\end{tabular}
\end{center}

\section{Abbreviations}\label{app:b}

\begin{center}\small
\begin{tabularx}{\textwidth}{@{}l>{\raggedright\arraybackslash}X@{}}
\toprule
Term & Definition \\
\midrule
CIN, MCAPE & Convective inhibition; most-unstable convective available potential energy \\
CSI, ETS, FBI & Critical success index; equitable threat score; frequency bias index \\
FSS & Fractions skill score \\
GNSS & Global navigation satellite system \\
IMD & India Meteorological Department \\
KSDMA & Kerala State Disaster Management Authority \\
MAE, RMSE & Mean absolute error; root-mean-square error \\
MCGM & Municipal Corporation of Greater Mumbai \\
NSE & Nash–Sutcliffe efficiency \\
POA & Plane of array (irradiance on the tilted module plane) \\
POD, FAR, POFD & Probability of detection; false alarm ratio; probability of false detection \\
WFS & WeatherEx Forecasting System \\
\bottomrule
\end{tabularx}
\end{center}

\end{document}